\documentclass[11pt]{article}
\usepackage{times}
\usepackage{latexsym}
\usepackage{epsfig,enumerate,amsmath,amsfonts,amssymb,setspace}
\usepackage{indentfirst}
\usepackage{wrapfig,lipsum}
\usepackage{epsfig}
\usepackage{graphicx}
\usepackage{amsmath}
\usepackage{amsthm}
\usepackage{tikz}
\usepackage{subcaption}
\usetikzlibrary{arrows.meta,fit,backgrounds}

\usetikzlibrary{positioning}
\usetikzlibrary{shapes.geometric}
\usepackage{algorithm}
\usepackage{algorithmic}

\usepackage{url}
\usepackage[colorlinks=true,
            linkcolor=blue,
            citecolor=blue,
            urlcolor=blue]{hyperref}

\usepackage{cleveref}
\providecommand{\keywords}[1]{\textbf{Keywords:} #1}
\usepackage[T1]{fontenc}
\usepackage[utf8]{inputenc}
\usepackage{authblk}
\usepackage[algo2e,ruled,vlined]{algorithm2e}
\newtheorem{theorem}{Theorem}[section]
\newtheorem{lemma}{Lemma}[section]
\newtheorem{corollary}{Corollary}[section]

\newtheorem{claim}{Claim}[section]

\newtheorem{observation}{Observation}
\theoremstyle{remark}

\newtheorem{proposition}{Proposition}

\newcommand{\dsdn}{\gamma_{\mathrm{ds}}}

\newcommand{\dsds}{\textsc{DS-Dom} set\xspace}
\newcommand{\dds}{$2$-dominating set\xspace}

\hypersetup{pdftitle={Dual-server domination on star-convex and comb-convex bipartite graphs}}

\title{Dual-Server Domination in Graphs: Complexity and Connections with 2-Domination}

\author[1]{Sandeep Kumar \thanks{d24176@students.iitmandi.ac.in}}
\author[1]{Musarof Hossain \thanks{d24174@students.iitmandi.ac.in}}
\author[1]{Vikash Tripathi \thanks{vikash@iitmandi.ac.in}}
\author[1]{Mirza Galib Anwarul Husain Baig \thanks{mirza@iitmandi.ac.in}}
\affil[1]{Indian Institute of Technology Mandi, Himachal Pradesh, India}

\begin{document}
\maketitle

\begin{abstract}
In a graph $G=(V,E)$, a dominating set $D$ is called a {\em dual-server dominating set} of $G$ if $D$ can be partitioned into two nonempty sets $D_1$ and $D_2$ such that each vertex $v\in V(G)\setminus D$ has a neighbor in each of $D_1$ and $D_2$. The minimum cardinality of {\em dual-server dominating set} is denoted by$\gamma_{\rm ds}(G)$, and let $\gamma_2(G)$ be
the $2$-domination number. We prove that every $2$-dominating set
of a strongly chordal graph or a chordal bipartite graph admits a
dual-server partition. On strongly chordal graphs, we compute a
minimum $2$-dominating set and its server partition in polynomial
time, answering Rautenbach's question on the complexity of
$2$-domination. Deciding whether $\gamma_{\rm ds}(G)=\gamma_2(G)$
is NP-hard even on bipartite graphs. For general graphs of order $n$, we give an exact
$O(2.5063^n)$-time algorithm. The decision problem is NP-complete
on bipartite graphs that admit both star and comb representations
on the same partite set. It is solvable in linear time on graphs of
maximum degree at most two and remains NP-complete on connected
planar bipartite graphs of maximum degree three. The optimization
problem is APX-complete on bipartite subcubic graphs. We also establish a sharp upper bound on $\gamma_{\rm ds}(G)$ in
terms of $n$ and $\gamma_2(G)$. For every fixed $k\ge 2$, infinitely
many connected bipartite graphs with $\gamma_2(G)=k$ attain this
bound. For minimum degree $\delta\ge 2$, we further prove that
$\gamma_{\rm ds}(G)\le 2n(1+\ln(\delta+1))/(\delta+1)$.

\end{abstract}

\noindent

\section{Introduction}

Throughout this paper, graphs are finite, simple, and undirected,
with at least two vertices. Let $G=(V,E)$ be a graph. A set
$D\subseteq V$ is a \emph{dominating set} if every vertex in
$V\setminus D$ has a neighbor in $D$. The minimum cardinality of
a dominating set is denoted by $\gamma(G)$. Domination and its
variants have been widely studied; see
\cite{haynes1998fundamentals,haynes1998domination,haynes2023domination}.
Fink and Jacobson~\cite{n-dominating_1} introduced
\emph{$k$-domination}. For a positive integer $k$, a set
$D\subseteq V$ is $k$-dominating if every vertex outside $D$ has
at least $k$ neighbors in $D$. The minimum cardinality of such a
set is denoted by $\gamma_k(G)$.

Chellali, Haynes, and Hedetniemi~\cite{chellali2026dual} studied
\emph{dual-server domination} as a refinement of $2$-domination.
A set $D\subseteq V$ is a \emph{dual-server dominating set} if it
can be partitioned into two nonempty sets $D_1$ and $D_2$ such
that every vertex outside $D$ has a neighbor in each set. We call
$(D_1,D_2)$ a \emph{server partition} of $D$. The minimum
cardinality of a dual-server dominating set is denoted by
$\gamma_{\mathrm{ds}}(G)$.

A simple motivation comes from network monitoring. Suppose that
two teams operate monitoring stations. Each location without a
station must have access to a station operated by each team.
A $2$-dominating set provides two neighboring stations at every
such location, but the same assignment of stations to teams must
work for all locations. This is the requirement captured by a
server partition.

Every dual-server dominating set is $2$-dominating, since its two
server classes provide distinct neighbors. Thus
$\gamma_2(G)\le\gamma_{\mathrm{ds}}(G)$. We study when equality
holds, how large the difference can be, and how to find a minimum
dual-server dominating set. The associated decision version of Dual-Server Domination is defined as follows:

\begin{center}
\fbox{
\begin{minipage}{0.92\linewidth}
\textsc{Dual-Server Domination (DSD)}\\
\textbf{Instance:} A graph $G = (V, E)$ of order at least two and a positive integer $k$.\\
\textbf{Question:} Does $G$ admit a dual-server dominating set of cardinality at most $k$?
\end{minipage}
}
\end{center}

We denote the decision problem by
\textsc{DSD}: given a graph $G$ and a positive integer $K$,
decide whether $\gamma_{\mathrm{ds}}(G)\le K$.

Chellali et al.~\cite{chellali2026dual} proved equality for trees
and showed that \textsc{DSD} is NP-complete on bipartite graphs
and on chordal graphs. They also studied two related total
domination parameters~\cite{chellali2026total}. Banerjee et
al.~\cite{banerjee2026complexity} established equality for
threshold graphs, chain graphs, block graphs, and proper interval
graphs. They proved NP-completeness on several graph classes,
including planar graphs, and constructed split graphs for which
$\gamma_2(G)=3$ while $\gamma_{\mathrm{ds}}(G)$ is arbitrarily
large. The same parameter had previously been studied by Bonomo
et al.~\cite[Definition~2.10]{bonomo2018domination} under the name
\emph{rainbow $2$-domination}. Their bipartite construction
in Proposition~5.8 is the $k=3$ case of the extremal family
considered here.

\noindent\textbf{Our Contributions. }In this paper, we investigate dual-server domination from
structural, computational, and approximation-theoretic
perspectives. Our main contributions are summarized below.
\begin{itemize}
\item \textbf{Relationship with $2$-domination.}
We prove that every $2$-dominating set of a strongly chordal graph
or a chordal bipartite graph admits a server partition. Hence
$\gamma_2(G)=\gamma_{\mathrm{ds}}(G)$ on both classes. Deciding
whether these parameters are equal is NP-hard even on bipartite
graphs.

\item \textbf{Algorithms.}
Rautenbach~\cite[Section~4.3]{brandstadt2011exploiting} asked
whether a minimum $2$-dominating set of a strongly chordal graph
can be found in polynomial time. We give a polynomial-time
algorithm that finds such a set and partitions it into two server
classes. For general graphs of order $n$, we give an exact
$O(2.5063^n)$-time algorithm by fixing one server class and
computing a smallest compatible second class via
\textsc{Minimum Set Cover}.

\item \textbf{Complexity on restricted graph classes.}
For every fixed integer $q\ge 2$, \textsc{DSD} is NP-complete on
bipartite graphs of diameter three with
$\kappa(G)=\delta(G)=q$ that admit both a star representation and
a comb representation on the same partite set. This holds even
when both representations are supplied. We also give a linear-time
algorithm for graphs of maximum degree at most two. For maximum
degree three, we strengthen the planar hardness result of Banerjee
et al.~\cite{banerjee2026complexity} by proving NP-completeness on
connected planar bipartite subcubic graphs.

\item \textbf{Approximability.}
We prove that \textsc{Minimum Dual-Server Domination} is
APX-complete on bipartite subcubic graphs. Hence it admits no
polynomial-time approximation scheme on this class unless
$\mathrm{P}=\mathrm{NP}$.

\item \textbf{Bounds.}
We establish a sharp upper bound on $\gamma_{\mathrm{ds}}(G)$
in terms of the order of $G$ and $k=\gamma_2(G)$. For every fixed
$k\ge 2$, infinitely many connected bipartite graphs attain the
bound. For each fixed $k\ge 3$, both the difference and the ratio
between $\gamma_{\mathrm{ds}}(G)$ and $\gamma_2(G)$ are unbounded
within this family. We also prove that
$\gamma_{\mathrm{ds}}(G)\le 2n(1+\ln(\delta+1))/(\delta+1)$
for graphs of order $n$ and minimum degree $\delta\ge 2$.
\end{itemize}

\paragraph{Organization of the paper.}
Section~2 introduces the notation and definitions. Section~3
studies the relationship between dual-server domination and
$2$-domination. Section~4 presents the algorithms. Sections~5
and~6 give the complexity and approximation results, respectively.
Section~7 establishes the upper bounds and gives the extremal
construction. Section~8 concludes with open questions.


\section{Preliminaries}
\label{sec:preliminaries}

Throughout this paper, all graphs are assumed to be finite,
simple, and undirected, with at least two vertices, unless
otherwise stated. For a positive integer $k$, we use $[k]$
to denote the set $\{1,2,\ldots,k\}$.

For a graph $G=(V,E)$, we denote its vertex set and edge set
by $V(G)$ and $E(G)$, respectively. The order and size of $G$
are denoted by $n=|V(G)|$ and $m=|E(G)|$, respectively.
For a vertex $v\in V(G)$, its open neighborhood is defined as
$N_G(v)=\{u\in V(G):uv\in E(G)\}$, and its closed neighborhood
is defined as $N_G[v]=N_G(v)\cup\{v\}$.
For a subset $S\subseteq V(G)$, we define
$N_G(S)=\bigcup_{v\in S}N_G(v)$ and
$N_G[S]=N_G(S)\cup S$.
When the underlying graph is clear from the context, we omit
the subscript $G$.

For a vertex $v\in V(G)$, let $\deg_G(v)=|N_G(v)|$ denote
its degree. The minimum and maximum degrees of $G$ are
denoted by $\delta(G)$ and $\Delta(G)$, respectively.
A vertex of degree one is called a pendant vertex or a leaf.
A graph is called subcubic if its maximum degree is at most
three and cubic if every vertex has degree exactly three.

For a subset $S\subseteq V(G)$, we denote by $G[S]$ the
subgraph of $G$ induced by $S$, and write $G-S$ for
$G[V(G)\setminus S]$. We use $P_n$, $C_n$, and $K_n$
to denote the path, cycle, and complete graph on $n$
vertices, respectively.

The following observations follow directly from the
definitions of domination, $2$-domination, and dual-server
domination.

\begin{observation}\label{obs:domination-inequality}
For every graph $G$, $\gamma(G)\leq\gamma_2(G)\leq\gamma_{\mathrm{ds}}(G)$.
\end{observation}

\begin{observation}\label{obs:forced-vertices}
Every vertex of degree at most one belongs to every
$2$-dominating set and every dual-server dominating set
of $G$.
\end{observation}


\section{Dual-Server Domination and $2$-Domination}
\label{sec:relationship}

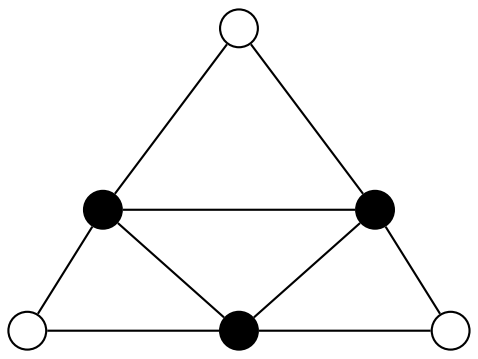
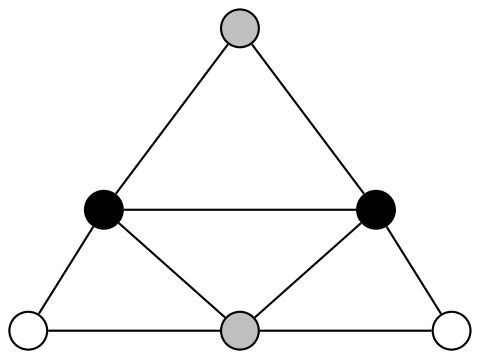
\begin{figure}[ht]
    \centering

    \begin{subfigure}[b]{0.42\textwidth}
        \centering
        \begin{tikzpicture}[
            scale=0.50,
            every node/.style={
                circle,
                draw,
                minimum size=2.5mm,
                inner sep=0pt
            }
        ]

        \node[fill=white] (v1) at (0,4) {};
        \node[fill=black] (v2) at (-1.8,1.6) {};
        \node[fill=black] (v3) at (1.8,1.6) {};
         \node[fill=white] (v4) at (-2.8,0) {};
        \node[fill=black] (v5) at (0,0) {};
        \node[fill=white] (v6) at (2.8,0) {};

        \draw (v1) -- (v2);
        \draw (v1) -- (v3);
        \draw (v2) -- (v3);
        \draw (v2) -- (v4);
        \draw (v2) -- (v5);
        \draw (v3) -- (v5);
        \draw (v3) -- (v6);
        \draw (v4) -- (v5);
        \draw (v5) -- (v6);

        \end{tikzpicture}
        \caption{$\gamma_{2}(G)=3$}
        \label{fig:gamma2-example}
    \end{subfigure}
    \hfill
    \begin{subfigure}[b]{0.42\textwidth}
        \centering
        \begin{tikzpicture}[
            scale=0.50,
            every node/.style={
                circle,
                draw,
                minimum size=2.5mm,
                inner sep=0pt
            }
        ]

        \node[fill=gray!50] (v1) at (0,4) {};
        \node[fill=black] (v2) at (-1.8,1.6) {};
        \node[fill=black] (v3) at (1.8,1.6) {};
        \node[fill=white] (v4) at (-2.8,0) {};
        \node[fill=gray!50] (v5) at (0,0) {};
        \node[fill=white] (v6) at (2.8,0) {};

        \draw (v1) -- (v2);
        \draw (v1) -- (v3);
        \draw (v2) -- (v3);
        \draw (v2) -- (v4);
        \draw (v2) -- (v5);
        \draw (v3) -- (v5);
        \draw (v3) -- (v6);
        \draw (v4) -- (v5);
        \draw (v5) -- (v6);

        \end{tikzpicture}
        \caption{$\dsdn(G)=4$}
        \label{fig:gamma2-example-copy}
    \end{subfigure}
 \caption{Graph illustrating strict inequalities in a chordal graph.}
 \label{fig:strict_inequality}
\end{figure}

Every dual-server dominating set is a $2$-dominating set. Hence
$\gamma_2(G)\leq\gamma_{\mathrm{ds}}(G)$ for every graph $G$ of
order at least two. Chellali et al.~\cite{chellali2026dual} proved
that equality holds for trees, and Banerjee et
al.~\cite{banerjee2026complexity} established equality for threshold
graphs, chain graphs, block graphs, and proper interval graphs.
 We observe that for a chordal graph $G$, the inequality can be strict. An example, for the chordal graph given in Fig.~\ref{fig:strict_inequality}, $\gamma_2(G)=3$ and $\gamma_{\rm ds}(G) =4$.

In this section, we prove that every $2$-dominating set of a
strongly chordal graph or a chordal bipartite graph admits a
dual-server partition. Consequently, $\gamma_2(G)=\gamma_{\mathrm{ds}}(G)$
on both classes. The strongly chordal case includes trees, threshold
graphs, block graphs, and proper interval graphs, while the chordal
bipartite case includes chain graphs. Finally, we investigate the
computational complexity of deciding whether these two
parameters coincide even on bipartite graphs.

\subsection{Strongly Chordal Graphs}
\label{subsec:strongly-chordal}

A chordal graph is called \emph{strongly chordal} if every even cycle of length at least six has a chord joining two vertices at an odd distance along the cycle. The class of strongly chordal graphs includes several well-studied graph classes, such as trees, block graphs, and interval graphs.

To establish our result, we first recall some terminology and known results from hypergraph theory.

A \emph{hypergraph} is a pair $\mathcal{H}=(U,\mathcal{F})$, where $U$ is a finite set of vertices and $\mathcal{F}$ is a collection of nonempty subsets of $U$, called \emph{hyperedges}. A cycle of length $k\geq 2$ in a hypergraph
$\mathcal{H}=(U,F)$ is an alternating sequence $u_1e_1u_2e_2\cdots u_ke_ku_1$, where $u_1,\ldots,u_k$ are distinct vertices, $e_1,\ldots,e_k$ are distinct hyperedges, and
$\{u_i,u_{i+1}\}\subseteq e_i$ for every $i\in[k]$, with indices taken modulo $k$.
A hypergraph is called \emph{balanced} if, for every odd cycle, at least one of the
hyperedges of the cycle contains at least three vertices of that cycle. It is called \emph{totally balanced} if every cycle of length at least three
has this property. Clearly, every totally balanced hypergraph is balanced.

A \emph{proper $2$-coloring} of a hypergraph is an assignment of two colors to its vertices such that no hyperedge is monochromatic. The following result is due to Berge.

\begin{theorem}[Berge \cite{Hypergraph_1}]
\label{thm:berge}
Every balanced hypergraph in which each hyperedge has cardinality at least two admits a proper $2$-coloring.
\end{theorem}

For a graph $G=(V,E)$, its \emph{closed-neighborhood matrix} $M(G)$ is the $(0,1)$-matrix whose rows and columns are indexed by $V$, where
\[
M(G)_{uv}=
\begin{cases}
    1, & \text{if } v\in N_G[u],\\
    0, & \text{otherwise}.
\end{cases}
\]
By a characterization due to Farber \cite{farber1983characterizations}, a graph is strongly chordal if and only if its closed-neighborhood matrix is totally balanced.

We now establish the following result.

\begin{theorem}\label{thm:strongly-chordal}
Let $G$ be a strongly chordal graph of order at least two. Then every $2$-dominating set of $G$ is a dual-server dominating set. In particular, $\gamma_{\mathrm{ds}}(G)=\gamma_2(G)$.
\end{theorem}

\begin{proof}
Let $D$ be a $2$-dominating set of $G$. If $D=V(G)$, then since $|V(G)|\ge 2$, any partition of $D$ into two nonempty sets satisfies the dual-server domination condition. Hence, assume that $D\neq V(G)$.

Consider the hypergraph $\mathcal{H}_D=(D,\mathcal{F}_D)$, where $\mathcal{F}_D=\{N_G(v)\cap D:v\in V(G)\setminus D\}$. Since $D$ is a $2$-dominating set, every hyperedge of $\mathcal{H}_D$ has cardinality at least two. As $G$ is strongly chordal, its closed-neighborhood matrix $M(G)$ is totally balanced. Because $u \neq v$ for every $v\in V(G)\setminus D$ and $u\in D$, we have $u\in N_G[v]$ if and only if $u\in N_G(v)$; hence the incidence matrix of $\mathcal{H}_D$ is obtained from $M(G)$ by retaining the rows indexed by $V(G)\setminus D$ and the columns indexed by $D$, and removing duplicate rows. Since total balancedness is preserved under taking submatrices, $\mathcal{H}_D$ is totally balanced and, in particular, balanced. 

By \Cref{thm:berge}, the hypergraph $\mathcal{H}_D$ admits a proper $2$-coloring. Let $D_1$ and $D_2$ be the corresponding disjoint color classes. For every vertex $v\in V(G)\setminus D$, the set $N_G(v)\cap D$ is a hyperedge of $\mathcal{H}_D$ and therefore intersects both $D_1$ and $D_2$, so $N_G(v)\cap D_1\neq\emptyset$ and $N_G(v)\cap D_2\neq\emptyset$. Since $V(G)\setminus D\neq\emptyset$, this also guarantees that both $D_1$ and $D_2$ are nonempty. Thus, $D=D_1\cup D_2$ is a dual-server dominating set.

In particular, if $D$ is a minimum $2$-dominating set, then $\gamma_{\mathrm{ds}}(G)\leq |D|=\gamma_2(G)$. Combining this with $\gamma_2(G)\leq\gamma_{\mathrm{ds}}(G)$ for any graph $G$, we obtain $\gamma_{\mathrm{ds}}(G)=\gamma_2(G)$.
\end{proof}



\subsection{Chordal Bipartite Graphs}
\label{subsec:chordal-bipartite}

A bipartite graph is called chordal bipartite if it
contains no induced cycle of length at least six.
We show that the equality between the dual-server
domination number and the $2$-domination number
also holds for this graph class.


\begin{theorem}\label{thm:chordal_bipartite}

Let $G$ be a chordal bipartite graph.
Then every $2$-dominating set of $G$ is a
dual-server dominating set. In particular, $\gamma_{\rm ds}(G)=\gamma_2(G)$.
\end{theorem}

\begin{proof}
Let $G=(X, Y, E)$ be a chordal bipartite graph. From Observation \ref{obs:domination-inequality}, we have $\gamma_\mathrm{2}(G)\leq \dsdn(G)$.

\noindent For the reverse inequality, let $G=(X,Y,E)$ be a chordal bipartite graph,
and let $D$ be an arbitrary $2$-dominating set of $G$. Let $D_X=D\cap X$ and $D_Y=D\cap Y$. We show that $D$ is a DS-DOM set of $G$. If $D=V(G)$, then any partition of $D$ into two nonempty sets satisfies the dual-server domination condition. Hence, assume that $V(G)\setminus D\neq\emptyset$. Define the hypergraph $\mathcal{H}_X=(D_Y,\mathcal{E}_X)$, where $\mathcal{E}_X=\{N_G(x)\cap D_Y:x\in X\setminus D\}$ and $\mathcal{H}_Y=(D_X,\mathcal{E}_Y)$, where $\mathcal{E}_Y=\{N_G(y)\cap D_X:y\in Y\setminus D\}$.

We first show that $\mathcal{H}_X$ is totally balanced. Let $C=y_1e_1y_2e_2\ldots y_ke_ky_1$ be a cycle of $\mathcal{H}_X$ of length $k\geq3$. For each $i\in[k]$, choose $x_i\in X\setminus D$ corresponding to $e_i=N_G(x_i)\cap D_Y$. Since $y_i,y_{i+1}\in e_i$, where the indices are taken modulo $k$, we have $x_i y_i,x_i y_{i+1}\in E(G)$. Consequently, $y_1x_1y_2x_2\ldots y_kx_ky_1$ is a cycle of $G$ of length $2k\geq6$. Since $G$ is chordal bipartite, this cycle has a chord. Because $G$ is bipartite, every chord joins some $x_i$ to some $y_j$. Moreover, since it is a chord, $y_j$ is distinct from the two vertices $y_i$ and $y_{i+1}$ already adjacent to $x_i$ on the cycle. Hence, $y_j\in N_G(x_i)\cap D_Y=e_i$. Thus, $e_i$ contains the three vertices $y_i$, $y_{i+1}$, and $y_j$ of the cycle $C$. Therefore, every cycle of $\mathcal{H}_X$ of length at least $3$ has an edge containing three vertices of the cycle. Hence, $\mathcal{H}_X$ is totally balanced and, in particular, balanced.

Moreover, every hyperedge of $\mathcal{H}_X$ has size at least two. Indeed, for every $x\in X\setminus D$, since $D$ is a \dds, $|N_G(x)\cap D|\geq2$. Since $G$ is bipartite and $N_G(x)\subseteq Y$, we have $N_G(x)\cap D=N_G(x)\cap D_Y$. Therefore, $|N_G(x)\cap D_Y|\geq2$. Thus, every hyperedge of $\mathcal{H}_X$ has size at least two.

Since $\mathcal{H}_X$ is balanced and every hyperedge
of $\mathcal{H}_X$ has cardinality at least two, \Cref{thm:berge} implies that $\mathcal{H}_X$ admits a proper $2$-coloring; therefore, there is a partition $D_Y=D^1_Y\cup D^2_Y$, such that every hyperedge of $\mathcal{H}_X$ contains a vertex of $D^1_Y$ and a vertex of $D^2_Y$. Since every $x\in X\setminus D$ satisfies $N_G(x)\cap D_Y\in\mathcal{E}_X$, every vertex $x\in X\setminus D$ has a neighbor in $D^1_Y$ and a neighbor in $D^2_Y$. Similarly, there is a partition $D_X=D^1_X\cup D^2_X$, such that every hyperedge of $\mathcal{H}_Y$ contains a vertex of $D^1_X$ and a vertex of $D^2_X$.

Now define $D_1=D^1_X\cup D^1_Y$ and $D_2=D^2_X\cup D^2_Y$. Since $D_X\subseteq X$, $D_Y\subseteq Y$, and $X\cap Y=\emptyset$, we have $D=D_1\cup D_2$ and $D_1\cap D_2=\emptyset$. Let $v\in V(G)\setminus D$. If $v\in X\setminus D$, then $N_G(v)\cap D_Y\in\mathcal{E}_X$. Hence, this hyperedge contains a vertex of $D^1_Y$ and a vertex of $D^2_Y$. Therefore, $v$ has a neighbor in $D^1_Y\subseteq D_1$ and a neighbor in $D^2_Y\subseteq D_2$. Similarly, if $v\in Y\setminus D$, then $N_G(v)\cap D_X\in\mathcal{E}_Y$. Hence, this hyperedge contains a vertex of $D^1_X$ and a vertex of $D^2_X$. Therefore, $v$ has a neighbor in $D^1_X\subseteq D_1$ and a neighbor in $D^2_X\subseteq D_2$.

Thus, every vertex of $V(G)\setminus D$ has at least one neighbor in $D_1$ and at least one neighbor in $D_2$. Since $V(G)\setminus D\neq\emptyset$, both $D_1$
and $D_2$ are nonempty. Hence, $D$ is a \dsds of $G$. As $D$ was arbitrary,
every $2$-dominating set of $G$ is a \dsds. In particular, if $D$ is a minimum $2$-dominating set of $G$, then $\gamma_{ds}(G)\leq |D|=\gamma_2(G)$. Combining this with
$\gamma_2(G)\leq\gamma_{ds}(G)$, we obtain $\gamma_{ds}(G)=\gamma_2(G)$.

\end{proof}

\subsection{Hardness of Deciding Equality}
\label{subsec:equality-hardness}

In the preceding subsections, we identified graph
classes on which $\gamma_{\mathrm{ds}}(G)=\gamma_2(G)$
and showed that the difference between these two
parameters can be arbitrarily large on general graphs.
This naturally raises the question of whether their
equality can be decided efficiently. We show that
this problem is computationally hard, even when
restricted to bipartite graphs.

A hypergraph $\mathcal{H}=(U,\mathcal{F})$ is called
$3$-uniform if every hyperedge has cardinality exactly
three. The \textsc{3-Uniform Hypergraph 2-Colorability}
problem asks whether a given $3$-uniform hypergraph
admits a proper $2$-coloring. This problem is known
to be NP-complete
\cite{lovasz1973coverings,dinur2005hardness}.

\begin{theorem}
    \label{thm:np-hard}
   
    For an arbitrary graph \(G = (V, E)\), deciding whether \(\gamma_{\rm ds}(G) = \gamma_2(G)\) is NP-hard, even when restricted to bipartite
graphs.
\end{theorem}

\begin{proof}
To demonstrate the hardness of the problem, we establish a reduction from the well-studied NP-hard problem known as the $2$-colorable $3$-uniform hypergraph problem~\cite{dinur2005hardness,lovasz1973coverings}. Recall that, given a $3$-uniform hypergraph $\mathcal{H}=(U, F)$, the hypergraph $2$-colorability problem asks to decide whether there exists a coloring $f: U\longrightarrow\{0,1\}$ such that no edge $e\in F$ is monochromatic. Let $\mathcal{H}=(U, F)$ be an instance of the $3$-uniform hypergraph $2$-colorable problem. We may assume that $F\neq\emptyset$, since a hypergraph without hyperedges is trivially $2$-colorable. Now, we construct a graph $G_{\mathcal{H}}=(V_{\mathcal{H}}, E_{\mathcal{H}})$ such that $\mathcal{H}$ is $2$-colorable with no edge $e$ is monochromatic if and only if $\gamma_{\mathrm{ds}}(G_{\mathcal{H}})=\gamma_{2}(G_{\mathcal{H}})$. Given a $3$-uniform hypergraph $2$-colorable instance $\mathcal{H}=(U, F)$, where $U=\{u_1,u_2,\ldots,u_n\}$, we construct a corresponding instance $G_{\mathcal{H}}=(V_{\mathcal{H}},E_{\mathcal{H}})$ as follows: For each vertex $u_i\in U$, we take a vertex $v_i$, and for each hyperedge \(e=\{u_i,u_j,u_k\}\in F\), we take a vertex $v_e $ in $G_{\mathcal{H}}$. We make a vertex $v_e$ adjacent to a vertex $v_i$ in $G_{\mathcal{H}}$ if $u_i \in e$. Additionally, to each vertex $v_i$, we add two vertex-disjoint paths $a_{i}^{1}b_{i}^{1}$ and $a_{i}^{2}b_{i}^{2}$. Formally, the construction of $G_{\mathcal{H}} = (V_{\mathcal{H}},E_{\mathcal{H}})$ is as follows:

\begin{itemize}
\item $V_{\mathcal{H}} = V_1 \cup V_2 \cup A \cup B$ such that $V_1 = \{v_i \mid u_i  \in U\}$, $V_2 = \{v_e \mid e \in F\}$, $A = \{a_i^1,a_i^2 \mid u_i \in U\}$, and $B = \{b_i^1,b_i^2 \mid u_i \in U\}$.
\item $E_{\mathcal{H}} = \{v_iv_e \mid u_i \in e, i \in [n] \text{ and } e \in F\} \cup \{v_ia_i^1, a_i^1b_i^1, v_ia_i^2, a_i^2b_i^2 \mid i \in [n]\}$.
\end{itemize}
By construction, $G_{\mathcal{H}}$ is bipartite with partite sets $V_1\cup B$ and $V_2\cup A$, since every edge of $G_{\mathcal{H}}$ has one endpoint in $V_1\cup B$ and the other in $V_2\cup A$. Moreover, $|V_{\mathcal{H}}|=5|U|+|F|$ and $|E_{\mathcal{H}}|=4|U|+3|F|$. Hence, the construction can be performed in polynomial time.
An illustration of the construction of $G_{\mathcal{H}}$ from a $3$-uniform hypergraph ${\mathcal{H}}$ is given in \Cref{Fig:Construction_1}. We first prove the following lemma.

\begin{lemma}\label{lemma:2dom}
 $\gamma_2(G_{\mathcal{H}})=3|V_1|$.
\end{lemma}

\begin{proof}
    For $v_{i}\in V_1$, define $\mathrm{P}(v_{i})=\{v_{i},a_i^1,a_i^2\}$, observe that sets $\mathrm{P}(v_i)$ are pairwise disjoint. Let $D$ be a $2$-dominating set. By Observation \ref{obs:forced-vertices}, every vertex of degree one must be in any $2$-dominating set; therefore $B\subseteq D$. In particular, $|D\cap B|=2|V_1|$. Next, we show that $|D \cap \mathrm{P}(v_{i})|\geq1$ for every $v_i\in V_1$. If $v_{i} \in D$ then we have  $|D \cap \mathrm{P}(v_{i})|\geq1$. Suppose $v_{i}\notin D$. Since the only neighbors of $a_i^j$ are $v_i$ and $b_i^j$ and $v_{i} \notin D$, hence $a_i^j \in D$. Thus, in both cases, we have $|D \cap \mathrm{P}(v_{i})|\geq 1$. 
    Since the sets $P(v_i)$ are pairwise disjoint, we obtain $|D\cap(V_1\cup A)|=\sum_{v_i\in V_1}|D\cap P(v_i)|\geq |V_1|$. Consequently, $|D|=|D\cap B|+|D\cap(V_1\cup A)|+|D\cap V_2|\geq 2|V_1|+|V_1|=3|V_1|$. Hence, $\gamma_2(G_{\mathcal{H}})\geq3|V_1|$. To prove the reverse inequality, we show that $D=V_1\cup B$ is a $2$-dominating set.
    To prove this, we need to prove that for every vertex $u \in V_2 \cup A$, $|N_{G_{\mathcal{H}}}(u) \cap D| \ge 2$. For each vertex $a_{i}^j \in A$, we have $N_{G_{\mathcal{H}}}(a_i^j) \cap D = \{b_i^j,v_i\}$. Thus, we have $|N_{G_{\mathcal{H}}}(a_i^j) \cap D| \ge 2$ for each $i \in [n]$ and $j \in [2]$. Now consider a vertex $v_e \in V_2$. Note that if $e=\{u_i,u_j,u_k\}$ then $v_e$ is adjacent to $v_i,v_j,v_k \in V_1$. Noting the fact that $V_1 \subseteq D$, we have $|N_{G_{\mathcal{H}}}(v_e) \cap D| \ge 3$. Thus, for every vertex $u \in V_2 \cup A$, $|N_{G_{\mathcal{H}}}(u) \cap D| \ge 2$. Consequently, $D$ is a \dds of $G_{\mathcal{H}}$. Thus, $\gamma_2(G_{\mathcal{H}}) \le 3|V_1|$. Hence, $\gamma_2(G_{\mathcal{H}}) = 3|V_1|$.
\end{proof}

\begin{figure}[ht]
\centering

\begin{minipage}[c]{0.25\textwidth}
\centering

\begin{tikzpicture}[
    scale=0.70,
    vertex/.style={
        circle,
        fill=black,
        minimum size=1.5mm,
        inner sep=0pt
    },
    label/.style={
        font=\small,
        inner sep=1pt
    }
]

    \draw[thick] (-1.2,-0.05) ellipse (1.7cm and 0.5cm);

    \draw[thick] (1.2,0) ellipse (1.7cm and 0.5cm);

    \draw[thick] (0,0) ellipse (1.7cm and 0.4cm);


    \node[vertex] (x1) at (-2.1,0) {};
    \node[vertex] (x2) at (-0.8,0) {};
    \node[vertex] (x3) at (0,0) {};
    \node[vertex] (x4) at (0.8,0) {};
    \node[vertex] (x5) at (2.1,0) {};

    \node at (-2.2,0.8) {$e_1$};
    \node at (0,0.8) {$e_2$};
    \node at (2.2,0.8) {$e_3$};


    \node[label, left=0.1pt of x1] {$u_1$};
    \node[label, left=0.1pt of x2] {$u_2$};
    \node[label, below=7pt of x3] {$u_3$};
    \node[label, right=0.1pt of x4] {$u_4$};
    \node[label, right=0.1pt of x5] {$u_5$};

\end{tikzpicture}

\vspace{2mm}

(a) A $3$-uniform hypergraph ${\mathcal{H}}=(U,F)$

\end{minipage}
\hspace{0.08\textwidth}
%
\begin{minipage}[c]{0.65\textwidth}
\centering

\begin{tikzpicture}[
    scale=0.9,
    vertex/.style={
        circle,
       fill=black,
        inner sep=0pt,
        minimum size=4pt,
        thick
    },
    every node/.style={scale=0.8}
]


\coordinate (e1) at (0,1);
\coordinate (e2) at (0,0);
\coordinate (e3) at (0,-1);


\coordinate (u1) at (2,2);
\coordinate (u2) at (2,1);
\coordinate (u3) at (2,0);
\coordinate (u4) at (2,-1);
\coordinate (u5) at (2,-2);


\draw[thick, black!80]
    (0,0) ellipse (0.2cm and 1.2cm);

\draw[thick, black!80]
    (2,0) ellipse (0.2cm and 2.4cm);

\draw[thick, black!80]
    (3.5,0) ellipse (0.2cm and 3cm);

\draw[thick, black!80]
    (5,0) ellipse (0.2cm and 3cm);


\coordinate (u11) at (3.5,2.3);
\coordinate (u12) at (3.5,1.7);
\coordinate (u13) at (3.5,1.3);
\coordinate (u14) at (3.5,0.7);
\coordinate (u15) at (3.5,0.3);
\coordinate (u16) at (3.5,-0.3);
\coordinate (u17) at (3.5,-0.7);
\coordinate (u18) at (3.5,-1.3);
\coordinate (u19) at (3.5,-1.7);
\coordinate (u110) at (3.5,-2.3);

\node[vertex] (vu11) at (u11) {};
\node[above right=0.5pt and 4pt] at (u11) {$a^1_1$};

\node[vertex] (vu12) at (u12) {};
\node[above right=0.5pt and 4pt] at (u12) {$a^2_1$};

\node[vertex] (vu13) at (u13) {};
\node[above right=0.5pt and 4pt] at (u13) {$a^1_2$};

\node[vertex] (vu14) at (u14) {};
\node[above right=0.5pt and 4pt] at (u14) {$a^2_2$};

\node[vertex] (vu15) at (u15) {};
\node[above right=0.5pt and 4pt] at (u15) {$a^1_3$};

\node[vertex] (vu16) at (u16) {};
\node[above right=0.5pt and 4pt] at (u16) {$a^2_3$};

\node[vertex] (vu17) at (u17) {};
\node[above right=0.5pt and 4pt] at (u17) {$a^1_4$};

\node[vertex] (vu18) at (u18) {};
\node[above right=0.5pt and 4pt] at (u18) {$a^2_4$};

\node[vertex] (vu19) at (u19) {};
\node[above right=0.5pt and 4pt] at (u19) {$a^1_5$};

\node[vertex] (vu110) at (u110) {};
\node[above right=0.5pt and 4pt] at (u110) {$a^2_5$};


\coordinate (u21) at (5,2.3);
\coordinate (u22) at (5,1.7);
\coordinate (u23) at (5,1.3);
\coordinate (u24) at (5,0.7);
\coordinate (u25) at (5,0.3);
\coordinate (u26) at (5,-0.3);
\coordinate (u27) at (5,-0.7);
\coordinate (u28) at (5,-1.3);
\coordinate (u29) at (5,-1.7);
\coordinate (u210) at (5,-2.3);

\node[vertex] (vu21) at (u21) {};
\node[right=4pt] at (u21) {$b^1_1$};

\node[vertex] (vu22) at (u22) {};
\node[right=4pt] at (u22) {$b^2_1$};

\node[vertex] (vu23) at (u23) {};
\node[right=4pt] at (u23) {$b^1_2$};

\node[vertex] (vu24) at (u24) {};
\node[right=4pt] at (u24) {$b^2_2$};

\node[vertex] (vu25) at (u25) {};
\node[right=4pt] at (u25) {$b^1_3$};

\node[vertex] (vu26) at (u26) {};
\node[right=4pt] at (u26) {$b^2_3$};

\node[vertex] (vu27) at (u27) {};
\node[right=4pt] at (u27) {$b^1_4$};

\node[vertex] (vu28) at (u28) {};
\node[right=4pt] at (u28) {$b^2_4$};

\node[vertex] (vu29) at (u29) {};
\node[right=4pt] at (u29) {$b^1_5$};

\node[vertex] (vu210) at (u210) {};
\node[right=4pt] at (u210) {$b^2_5$};


\node at (0,-1.6) {$V_2$};
\node at (2,-2.8) {$V_1$};
\node at (3.5,-3.5) {$A$};
\node at (5,-3.5) {$B$};


\node[vertex] (ve1) at (e1) {};
\node[left=4pt] at (e1) {$v_{e_1}$};

\node[vertex] (ve2) at (e2) {};
\node[left=4pt] at (e2) {$v_{e_2}$};

\node[vertex] (ve3) at (e3) {};
\node[left=4pt] at (e3) {$v_{e_3}$};


\node[vertex] (vu1) at (u1) {};
\node[left=4pt] at (u1) {$v_1$};

\node[vertex] (vu2) at (u2) {};
\node[above=2pt] at (u2) {$v_2$};

\node[vertex] (vu3) at (u3) {};
\node[above=2pt] at (u3) {$v_3$};

\node[vertex] (vu4) at (u4) {};
\node[above=2pt] at (u4) {$v_4$};

\node[vertex] (vu5) at (u5) {};
\node[left=4pt] at (u5) {$v_5$};



\draw (ve1) -- (vu1);
\draw (ve1) -- (vu2);
\draw (ve1) -- (vu3);

\draw (ve2) -- (vu2);
\draw (ve2) -- (vu3);
\draw (ve2) -- (vu4);

\draw (ve3) -- (vu3);
\draw (ve3) -- (vu4);
\draw (ve3) -- (vu5);


\draw (vu1) -- (vu11);
\draw (vu1) -- (vu12);

\draw (vu2) -- (vu13);
\draw (vu2) -- (vu14);

\draw (vu3) -- (vu15);
\draw (vu3) -- (vu16);

\draw (vu4) -- (vu17);
\draw (vu4) -- (vu18);

\draw (vu5) -- (vu19);
\draw (vu5) -- (vu110);


\draw (vu11) -- (vu21);
\draw (vu12) -- (vu22);

\draw (vu13) -- (vu23);
\draw (vu14) -- (vu24);

\draw (vu15) -- (vu25);
\draw (vu16) -- (vu26);

\draw (vu17) -- (vu27);
\draw (vu18) -- (vu28);

\draw (vu19) -- (vu29);
\draw (vu110) -- (vu210);

\end{tikzpicture}

\vspace{2mm}

(b) The constructed graph $G_{\mathcal{H}}$

\end{minipage}

\caption{Illustration of the construction of \(G_{\mathcal{H}}\) from an instance of \(3\)-uniform hypergraph $\mathcal{H}$ in \Cref{thm:np-hard}.}
\label{Fig:Construction_1}

\end{figure}

In order to conclude the hardness, we prove the following lemma:
\begin{lemma}\label{lemma:equality_hardness}
Hypergraph ${\mathcal{H}}$ admits a proper $2$-coloring if and only if $\gamma_{\mathrm{ds}}(G_{\mathcal{H}})=\gamma_{2}(G_{\mathcal{H}})$. 
\end{lemma}

\begin{proof}
     From \Cref{lemma:2dom}, we know that $\gamma_2(G_{\mathcal{H}})=3|V_1|$ and $D = V_1 \cup B$ is a $2$-dominating set of $G_{\mathcal{H}}$ of size $\gamma_{2}(G_{\mathcal{H}})$. Since every \dsds is a $2$-dominating set, hence $\gamma_{2}(G_{\mathcal{H}})\leq\gamma_{\mathrm{ds}}(G_{\mathcal{H}})$. To prove the reverse inequality, we show that if ${\mathcal{H}}$ admits a proper $2$-coloring, then $D$ is a \dsds of $G_{\mathcal{H}}$, implying that $\gamma_{\mathrm{ds}}(G_{\mathcal{H}}) \le |D| = \gamma_{2}(G_{\mathcal{H}})$. For this purpose, suppose ${\mathcal{H}}$ admits a proper $2$-coloring, say $f:U\longrightarrow\{0,1\}$. Given $f$, we define $D_1=\{v_i\mid f(u_i)=0\}\cup\{b_i^1,b_i^2\mid f(u_i)=1\}$ and $D_2=\{v_i\mid f(u_i)=1\}\cup\{b_i^1,b_i^2\mid f(u_i)=0\}$. We note that $D=D_1\cup D_2$ and $D_1 \cap D_2=\emptyset$. Next, we show that for each vertex $v \in V_{\mathcal{H}} \setminus D$, $N_{G_{\mathcal{H}}}(v) \cap D_1 \neq \emptyset$ and $N_{G_{\mathcal{H}}}(v) \cap D_2 \neq \emptyset$. Let $v\in V(G_{\mathcal{H}})\setminus D$. Then $v \in V_2 \cup A$. First consider a vertex $v_e \in V_2$ and let $v_e$ corresponds to a hyperedge $e = \{u_i,u_j,u_k\}$. Since $f$ is a proper two coloring of ${\mathcal{H}}$, there exists a vertex $x \in \{u_i,u_j,u_k\}$ such that $f(x)=0$ and there exists a vertex $y \in \{u_i,u_j,u_k\}$ such that $y \neq x$ and $f(y)=1$. Without loss of generality, we assume that $f(u_i) =0$ and $f(u_j) =  1$. By the construction of the sets $D_1$ and $D_2$, we note that $v_i \in D_1$ and $v_j \in D_2$. Thus $v_e$ has neighbors in $D_1$ as well as $D_2$. Next, consider a vertex $a_i^j\in A$.
By construction, $N_{G_{\mathcal{H}}}(a_i^j)=\{v_i,b_i^j\}$. If $f(u_i)=0$, then $v_i\in D_1$ and
$b_i^j\in D_2$. Otherwise, if $f(u_i)=1$, then $v_i\in D_2$ and $b_i^j\in D_1$. Thus, in either case, $a_i^j$ has a neighbor in each of $D_1$ and $D_2$. This proves that for each vertex $v \in V_{\mathcal{H}} \setminus D$, $N_{G_{\mathcal{H}}}(v) \cap D_1 \neq \emptyset$ and $N_{G_{\mathcal{H}}}(v) \cap D_2 \neq \emptyset$. Consequently $D$ is a \dsds of $G_{\mathcal{H}}$.  Therefore, $\gamma_\mathrm{ds}(G_{\mathcal{H}}) \leq |D|=3|V_1|=\gamma_2(G_{\mathcal{H}})$. Hence, we obtain $\gamma_\mathrm{ds}(G_{\mathcal{H}})=\gamma_2(G_{\mathcal{H}})=3|V_1|$.

       Conversely, suppose that $\gamma_{\mathrm{ds}}(G_{\mathcal{H}})=\gamma_2(G_{\mathcal{H}})=3|V_1|$. We now show that this equality implies the existence of a $2$-coloring of ${\mathcal{H}}$ in which no hyperedge is monochromatic. Let $D$ be a minimum \dsds of $G_H$. Since every \dsds is \dds. Hence $B\subseteq D$ and  $|D \cap \mathrm{P}(v_{i})|\geq 1$ for every $v_i\in V_1$. Since $|D|=3|V_1|$ and $|B|=2|V_1|$, $|D \cap \mathrm{P}(v_{i})| =  1$. Also, if $v_i \notin D$ then both $a_i^1$ and $a_i^2$ must be in $D$, contradicting the fact that $|D| = 3|V_1|$. Thus, we have $D \cap \mathrm{P}(v_{i}) =  \{v_i\}$, for each $i \in [|V_1|]$. This concludes that $D= V_1 \cup B$. Since $D$ is a \dsds of $G_{\mathcal{H}}$, $D$ can be partitioned into two sets $D_1$ and $D_2$ such that each vertex $v \in V_{\mathcal{H}} \setminus D$ has a neighbor in $D_1$ as well as a neighbor in $D_2$. We define a proper $2$-coloring $f$ of ${\mathcal{H}}$ as follows:
       \[
f(u_i)=
\begin{cases}
0, & \text{if }v_i\in D_1\\
1, & \text{if }v_i\in D_2
\end{cases}
\]
 Consider any hyperedge $e=\{u_i,u_j,u_k\}\in F$. The corresponding vertex $v_e$ belongs to $V_2$ and hence $v_e\notin D$. Since $D$ is a \dsds, $v_e$ has at least one neighbor in $D_1$ and at least one neighbor in $D_2$. The neighbors of $v_e$ are exactly $v_i,v_j,v_k$. Therefore, among $v_i,v_j,v_k$, at least one belongs to $D_1$ and at least one belongs to $D_2$. By the definition of $f$, the hyperedge $e$ contains at least one $0$ colored vertex and at least one $1$ colored vertex. Thus, $e$ is not monochromatic. Since $e$ was arbitrary, no hyperedge of ${\mathcal{H}}$ is monochromatic under $f$. Thus, $f$ is a proper $2$-coloring of hypergraph ${\mathcal{H}}$.

Therefore, ${\mathcal{H}}$ is $2$-colorable if and only if $\gamma_\mathrm{ds}(G_{\mathcal{H}})=\gamma_2(G_{\mathcal{H}})$. This completes the proof.
\end{proof}

The \Cref{lemma:equality_hardness} concludes the hardness.
\end{proof}


\section{Algorithms for Dual-Server Domination}
\label{sec:algorithm}
In this section, we present two algorithms for computing a minimum
dual-server dominating set together with a server partition. For
strongly chordal graphs, we first compute a minimum $2$-dominating
set in polynomial time and then partition it into two server classes.
For general graphs, we give an exact exponential-time algorithm
that enumerates the possible choices of the first server class and,
for each choice, computes a smallest compatible second class by
reducing the problem to \textsc{Minimum Set Cover}.
\subsection{A Polynomial-Time Algorithm for Strongly Chordal Graphs}
Liao and Chang~\cite[Section~5]{liao2003k} gave a linear-time
algorithm for $k$-tuple domination on strongly chordal graphs and
observed that their method does not extend directly to ordinary
$k$-domination. Rautenbach~\cite[Section~4.3]{brandstadt2011exploiting}
later asked whether a minimum $2$-dominating set can be computed
in polynomial time on strongly chordal graphs. We answer this
question affirmatively by reducing the problem to model counting
for $\beta$-acyclic CNF formulas. We then construct a server
partition of the resulting minimum $2$-dominating set, yielding
a polynomial-time algorithm for Minimum Dual-Server Domination
on strongly chordal graphs.

Algorithm~\ref{alg:strongly-chordal-dsd} summarizes the construction
used below in the proof of Theorem~\ref{thm:strongly-chordal-dsd-algorithm}.
It computes a minimum $2$-dominating set $D$ of $G$, partitions $D$
into two server classes $D_1$ and $D_2$, and returns $(D_1,D_2)$
together with $\gamma_{\rm ds}(G)=|D|$. The proof establishes the
correctness and polynomial running time of the algorithm.
\begin{algorithm}[ht]
\caption{\textsc{Strongly-Chordal-DSD}}
\label{alg:strongly-chordal-dsd}

\textbf{Input:} A strongly chordal graph $G=(V,E)$ of order $n\ge 2$\;\\
\textbf{Output:} A minimum server partition $(D_1,D_2)$ and
$\gamma_{\rm ds}(G)$\;\\
\textbf{Initialization:} $D\gets\emptyset$, $L\gets n+1$,
and $B\gets 2^L$\;

\Begin{
    Construct the formula $F$ from Step~1\;
    Introduce a fresh variable $y_{v,i}$ for each
    $(v,i)\in V\times[L]$\;
    Set $Q\gets F\land\bigwedge_{(v,i)\in V\times[L]}
    (\neg x_v\lor\neg y_{v,i})$\;
    Compute $M\gets\#Q$\;
    Let $h$ be the highest exponent with a nonzero digit in the
    base-$B$ representation of $M$\;
    Set $k\gets n-h$\;

    \ForEach{$v\in V$}{
        Compute $M\gets\#(Q\land\neg x_v)$\;\\
        \eIf{the base-$B$ digit of $M$ at exponent $n-k$ is positive}{
            $Q\gets Q\land\neg x_v$\;
        }{
            $Q\gets Q\land x_v$\;
            $D\gets D\cup\{v\}$\;
        }
    }

    \eIf{$D=V$}{
        Choose $u\in D$\;
        $D_1\gets\{u\}$ and $D_2\gets D\setminus\{u\}$\;
    }{
        For each $v\in V\setminus D$, set $T_v\gets N(v)\cap D$\;
        Compute a nest-point elimination order of
        $(D,\{T_v:v\in V\setminus D\})$\;
        Initialize $J$ with vertex set $D$ and no edges\;\\
        \ForEach{$v\in V\setminus D$}{
            Add to $J$ the edge joining the last two vertices
            of $T_v$ in this order\;
        }
        Let $D_1,D_2$ be the color classes of a proper
        $2$-coloring of $J$\;
    }
    \textbf{return} $(D_1,D_2)$ and $k$\;
}
\end{algorithm}

\begin{theorem}\label{thm:strongly-chordal-dsd-algorithm}
Let $G=(V,E)$ be a strongly chordal graph of order $n\ge 2$.
A minimum $2$-dominating set $D$ of $G$ and a partition of $D$
into two server classes can be computed in polynomial time.
Consequently, Minimum Dual-Server Domination is polynomial-time
solvable on strongly chordal graphs.
\end{theorem}

\begin{proof}

Let $F=\bigwedge_{i=1}^{m} C_i$ be a CNF formula with variable set $X$.
Write $\#F=|\{\sigma:X\to\{0,1\}:\sigma\models F\}|$ for the number
of satisfying assignments of $F$, where $\sigma\models F$ denote $\sigma$ satisfies $F$. Viewing each clause $C_i$ as a set
of literals, define its \emph{scope} by
$\operatorname{scope}(C_i)=\{x\in X:\{x,\neg x\}\cap C_i\ne\emptyset\}$.
The \emph{clause hypergraph} of $F$ is
$\mathcal H(F)=(X,\{\operatorname{scope}(C_i):i\in[m]\})$.

Let $\mathcal H=(V,\mathcal E)$ be a finite hypergraph. A vertex
$v\in V$ is a \emph{nest point} of $\mathcal H$ if, for every
$e,f\in\mathcal E$ with $v\in e\cap f$, either $e\subseteq f$ or
$f\subseteq e$. For $U\subseteq V$, let
$\mathcal H|_U=(U,\{e\cap U:e\in\mathcal E,\ e\cap U\ne\emptyset\})$.
The hypergraph $\mathcal H$ is \emph{$\beta$-acyclic} if there exists
an ordering $(v_1,\ldots,v_n)$ of $V$ such that, for every $i\in[n]$,
$v_i$ is a nest point of $\mathcal H|_{\{v_i,\ldots,v_n\}}$.

Deleting hyperedges, restricting the vertex set, and adding singleton
hyperedges preserve $\beta$-acyclicity. Indeed, deleting hyperedges
preserves the inclusion order among the remaining hyperedges.
Restricting to $U\subseteq V$ preserves the elimination order on $U$,
since $e\subseteq f$ implies $e\cap U\subseteq f\cap U$.
Finally, a singleton $\{v\}$ is contained in every hyperedge containing $v$.

We use two known results. First, if $G$ is strongly chordal, then its
closed-neighborhood hypergraph
$\mathcal N(G)=(V(G),\{N_G[v]:v\in V(G)\})$ is $\beta$-acyclic
by Farber's characterization~\cite{farber1983characterizations}.
Second, if $\mathcal H(F)$ is $\beta$-acyclic, then $\#F$ can be
computed in polynomial time~\cite{brault2014understanding}.

\medskip
\noindent\emph{Step 1. Encode the $2$-dominating sets.}
For each $v\in V$, introduce a Boolean variable $x_v$, where $x_v=1$
means that $v$ is selected.
For each $v\in V$, include the clause
$A_v=\bigvee_{w\in N[v]}x_w$. For each $u\in N(v)$, also include
the clause
$B_{v,u}=\neg x_u\lor\bigl(\bigvee_{w\in N[v]\setminus\{u\}}x_w\bigr)$.
Let $F$ be the conjunction of these clauses.

Let $\sigma$ be a truth assignment and let
$D=\{v\in V:\sigma(x_v)=1\}$. 
\begin{claim}
    $\sigma\models F$ if and only if $D$ is a $2$-dominating set of $G$.
\end{claim}
\begin{proof}
   
Suppose that $\sigma\models F$. We show that every vertex outside
$D$ has at least two neighbors in $D$. Let $v\in V\setminus D$.
Since $\sigma(x_v)=0$ and the clause $A_v=\bigvee_{w\in N[v]}x_w$
is satisfied, there exists a vertex $u\in N(v)$ such that
$\sigma(x_u)=1$. Thus $u\in D$. Now consider the clause
$B_{v,u}=\neg x_u\lor\bigl(\bigvee_{w\in N[v]\setminus\{u\}}x_w\bigr)$.
Since $\sigma(x_u)=1$, the literal $\neg x_u$ is false. As
$B_{v,u}$ is satisfied, there exists a vertex
$w\in N[v]\setminus\{u\}$ such that $\sigma(x_w)=1$.
Moreover, $w\ne v$ because $\sigma(x_v)=0$. Hence
$w\in N(v)\cap D$ and $w\ne u$. Therefore, $u$ and $w$ are two
distinct neighbors of $v$ in $D$. Since $v\in V\setminus D$ was
arbitrary, $D$ is a $2$-dominating set of $G$.

Conversely, suppose that $D$ is a $2$-dominating set of $G$. We show that
$\sigma$ satisfies every clause of $F$. Fix $v\in V$. If $v\in D$, then $\sigma(x_v)=1$. The literal $x_v$ occurs in $A_v$ and in every clause $B_{v,u}$ with $u\in N(v)$, since
$v\in N[v]\setminus\{u\}$. Thus every clause associated with $v$
is satisfied. If $v\notin D$, then there exist two distinct vertices
$a,b\in N(v)\cap D$. Since $\sigma(x_a)=1$, the clause $A_v$ is
satisfied. To verify the remaining clauses, fix any $u\in N(v)$.
As $a\ne b$, at least one of $a$ and $b$ belongs to
$N[v]\setminus\{u\}$. Its variable occurs as a positive literal
in $B_{v,u}$ and has value $1$. Hence $B_{v,u}$ is satisfied for
every $u\in N(v)$.

Thus $\sigma$ satisfies all clauses associated with every vertex
$v\in V$. Since $F$ is their conjunction, $\sigma\models F$.
\end{proof}

Every clause associated with $v$ has scope exactly $N[v]$. In
particular, $x_u$ still occurs in $B_{v,u}$ through the literal
$\neg x_u$. Hence the clause hypergraph of $F$ is the
closed-neighborhood hypergraph of $G$ and is $\beta$-acyclic.

\noindent\emph{Step 2. Compute a minimum $2$-dominating set.}
Put $L=n+1$ and $B=2^L$. Introduce a fresh Boolean variable
$y_{v,i}$ for each $(v,i)\in V\times[L]$, and let
$F^+=F\land\bigwedge_{(v,i)\in V\times[L]}(\neg x_v\lor\neg y_{v,i})$.
Each $y_{v,i}$ occurs in only one clause and can be eliminated first
as a nest point. The remaining scopes are those of $F$ together with
singletons, so $\mathcal H(F^+)$ is $\beta$-acyclic.

Let $a_j$ be the number of $2$-dominating sets of size $j$. By Step~1,
each such set $D$ corresponds to one satisfying assignment of $F$.
For $v\in D$, all $L$ variables $y_{v,i}$ are forced to zero.
For $v\notin D$, they are free and admit $B$ assignments.
Thus $D$ contributes $B^{n-j}$ extensions, giving
$\#F^+=\sum_{j=0}^{n}a_jB^{n-j}$. Since $a_j\le 2^n<B$, the
coefficient $a_j$ is exactly the digit at exponent $n-j$ in base $B$.
Hence, if $h$ is the highest exponent with a nonzero digit, then
$k=n-h=\gamma_2(G)$.

We next recover a $2$-dominating set of cardinality
$k=\gamma_2(G)$. Initialize $Q=F^+$ and $D=\emptyset$,
and process the vertices of $G$ in an arbitrary order.
Throughout the procedure, we maintain the existence of a
satisfying assignment of $Q$ in which exactly $k$ original
variables are assigned value $1$.
For each vertex $v\in V$, we determine whether a minimum
$2$-dominating set consistent with all previous choices
exists without $v$. For this purpose, consider the formula
$Q\land\neg x_v$ and compute its model count. Let $b_j$
denote the number of $2$-dominating sets of cardinality $j$
consistent with all previous choices and not containing $v$.
By the preceding counting argument, we have $\#(Q\land\neg x_v)=\sum_{j=0}^{n}b_jB^{n-j}$.
Since $0\leq b_j\leq a_j<B$, the digit at exponent $n-k$
in the base-$B$ representation of $\#(Q\land\neg x_v)$
is precisely $b_k$.

If $b_k>0$, there exists a minimum $2$-dominating set
consistent with all previous choices and not containing $v$.
Hence, we exclude $v$ by setting $Q\gets Q\land\neg x_v$.
Otherwise, $b_k=0$, implying that every minimum $2$-dominating
set consistent with the previous choices contains $v$.
In this case, we set $Q\gets Q\land x_v$ and
$D\gets D\cup\{v\}$. Initially, since $Q=F^+$ and $k=\gamma_2(G)$, there exists
a satisfying assignment of $Q$ with exactly $k$ original
variables assigned value $1$. By the above argument, each
iteration preserves the existence of such an assignment.
After processing all vertices, every original variable has
a fixed value, and $D$ consists precisely of the vertices
whose corresponding variables are assigned value $1$.
Consequently, $D$ is a $2$-dominating set of $G$ with
$|D|=k=\gamma_2(G)$. The procedure requires one model count to determine $k$
and at most $n$ additional model counts to recover $D$.
Every additional constraint is a unit clause of the form
$x_v$ or $\neg x_v$, whose scope is the singleton $\{x_v\}$.
Since adding singleton hyperedges preserves $\beta$-acyclicity,
all formulas considered during the procedure remain
$\beta$-acyclic. Moreover, $F^+$ contains $n^2+2n$ variables and $O(n^3)$
literal occurrences. Adding at most $n$ unit clauses
preserves its polynomial size. Since each model count is
at most $2^{n^2+2n}$, its binary representation requires
$O(n^2)$ bits. Thus, both model counting and base-$B$
digit extraction take polynomial time. Consequently,
a minimum $2$-dominating set $D$ of $G$ can be computed
in polynomial time.

\medskip
\noindent\emph{Step 3. Constructing a server partition.}
If $D=V$, any partition of $D$ into two nonempty sets is a
valid server partition, since $n\geq 2$.
Hence, assume that $V\setminus D\neq\emptyset$.
For every vertex $v\in V\setminus D$, define
$T_v=N(v)\cap D$. Since $D$ is a $2$-dominating set,
$|T_v|\geq 2$ for every $v\in V\setminus D$.
Consider the hypergraph $\mathcal H_D=(D,\{T_v:v\in V\setminus D\}).$
Since $v\notin D$, we have $T_v=N[v]\cap D$.
Thus $\mathcal H_D$ is obtained from $\mathcal N(G)$ by
retaining the hyperedges associated with vertices outside $D$
and restricting their vertex sets to $D$.
It follows that $\mathcal H_D$ is $\beta$-acyclic.

Let $(d_1,\ldots,d_k)$ be a nest-point elimination order of
$\mathcal H_D$. Construct a simple graph $J$ with vertex set
$D$ as follows. For each hyperedge $T_v$, identify the two
vertices of $T_v$ appearing last in the elimination order
and add an edge between them in $J$.
If several hyperedges yield the same edge, retain only one
copy of that edge.
We claim that $J$ is a forest.
Suppose, for a contradiction, that some vertex $d_i$ has
two distinct neighbors $d_j$ and $d_\ell$ appearing later
in the elimination order, where $i<j<\ell$.
By the construction of $J$, there exist two hyperedges
$T,T'$ whose last two vertices are $\{d_i,d_j\}$ and
$\{d_i,d_\ell\}$, respectively.
All other vertices of $T$ and $T'$ appear before $d_i$ in
the elimination order. Therefore, immediately before the
deletion of $d_i$, the corresponding residual hyperedges are $T\cap\{d_i,\ldots,d_k\}=\{d_i,d_j\}
\text{ and }
T'\cap\{d_i,\ldots,d_k\}=\{d_i,d_\ell\}.$
Both residual hyperedges contain $d_i$, but neither is contained
in the other, contradicting the fact that $d_i$ is a nest point
at this stage of the elimination order.
Consequently, every vertex of $J$ has at most one neighbor
appearing later in the elimination order.

Now suppose that $J$ contains a cycle $C$.
Let $d_i$ be the vertex of $C$ appearing earliest in the
elimination order. Both neighbors of $d_i$ on $C$ must
appear later than $d_i$, contradicting the preceding property.
Therefore, $J$ contains no cycle and is a forest.
Since every forest is bipartite, compute a proper $2$-coloring
of $J$, and let $D_1$ and $D_2$ be its two color classes.
Clearly, $D=D_1\cup D_2$ and $D_1\cap D_2=\emptyset$.
For every vertex $v\in V\setminus D$, the last two vertices
of $T_v$ are adjacent in $J$ and therefore receive distinct
colors. Since both vertices belong to $N(v)\cap D$, we obtain
$N(v)\cap D_1\neq\emptyset$ and
$N(v)\cap D_2\neq\emptyset$.
Moreover, since $V\setminus D\neq\emptyset$, the graph $J$
contains at least one edge, ensuring that both $D_1$ and
$D_2$ are nonempty.
Thus $(D_1,D_2)$ is a valid server partition of $D$.
Since every dual-server dominating set is a $2$-dominating
set and $D$ is a minimum $2$-dominating set, we have $\gamma_2(G)\leq\gamma_{\rm ds}(G)
\leq |D|=\gamma_2(G).$
Consequently, $D$ is a minimum dual-server dominating set
of $G$.

Finally, a nest-point elimination order of $\mathcal H_D$
can be computed greedily by testing whether the incident
hyperedges of a vertex are linearly ordered by inclusion.
After deleting any nest point, the remaining hypergraph is
still $\beta$-acyclic and hence admits a nest point whenever
it is nonempty. Since there are at most $n$ vertices and
$n$ hyperedges, this procedure takes polynomial time.
Constructing $J$ and computing its proper $2$-coloring also
take polynomial time.
Combining the three steps, a minimum dual-server dominating
set of $G$, together with its server partition, can be
computed in polynomial time.
\end{proof}

\subsection{An Exact Exponential-Time Algorithm for General Graphs}
\label{sec:exact-algorithm}

 Let $G$ be a graph of order $n$. Assigning each vertex to the first
server set, the second server set, or their complement yields an
$O^*(3^n)$-time algorithm for Minimum Dual-Server Domination.
We improve this bound by enumerating the possible first server sets
and, for each choice, finding a smallest compatible second server set
via a reduction to \textsc{Minimum Set Cover}. The resulting algorithm
runs in $O(2.5134^n)$ time with polynomial space or in $O(2.5063^n)$
time with exponential space. Throughout this subsection, we use the notation
$O^*(\cdot)$ to suppress factors polynomial in
the input size.

\subsubsection{Reduction to Minimum Set Cover}
\label{subsec:set-cover-reduction}

Let $G=(V,E)$ be a graph of order $n\geq 2$.
For a nonempty proper subset $D_1$ of $V$, define $A(D_1)=V\setminus N[D_1],~
B(D_1)=N(D_1)\setminus D_1,~C(D_1)=\{v\in B(D_1):N(v)\cap A(D_1)=\emptyset\}$.
Clearly, $D_1$, $A(D_1)$, and $B(D_1)$ form a
partition of $V$, and $C(D_1)\subseteq B(D_1)$. Intuitively, once the first server set $D_1$ is fixed,
every vertex of $A(D_1)$ must belong to the second
server set, since it has no neighbor in $D_1$.
On the other hand, every vertex of
$B(D_1)\setminus C(D_1)$ already has a neighbor in
both $D_1$ and $A(D_1)$. Thus, it remains to select
additional vertices to dominate $C(D_1)$.

The following lemma characterizes all possible choices
of the second server set when the first server set
is fixed.

\begin{lemma}\label{lem:fixed-part}
Let $\emptyset\neq D_1\subsetneq V$, and write
$A=A(D_1)$, $B=B(D_1)$, and $C=C(D_1)$.
A set $D_1\cup D_2$ is a dual-server dominating set
with associated partition $\{D_1,D_2\}$ if and only if $D_2=A\cup X$
for some $X\subseteq B$ satisfying $C\subseteq N[X]$.
\end{lemma}

\begin{proof}
Suppose first that $D_1\cup D_2$ is a dual-server
dominating set with associated partition
$\{D_1,D_2\}$. Since no vertex of $A$ has a neighbor
in $D_1$, we must have $A\subseteq D_2$.
Moreover, as $D_1\cap D_2=\emptyset$ and
$V\setminus D_1=A\cup B$, we can write
$D_2=A\cup X$, where $X=D_2\cap B$. We claim that $C\subseteq N[X]$.
Let $v\in C$. If $v\in X$, then $v\in N[X]$.
Otherwise, $v\in V\setminus(D_1\cup D_2)$, and hence
$v$ has a neighbor in $D_2$. Since
$N(v)\cap A=\emptyset$ by the definition of $C$,
this neighbor must belong to $X$.
Consequently, $v\in N[X]$. Thus, $C\subseteq N[X]$.

Conversely, suppose that $D_2=A\cup X$, where
$X\subseteq B$ and $C\subseteq N[X]$.
Clearly, $D_1\cap D_2=\emptyset$. We first observe that $D_2$ is nonempty.
If $A\neq\emptyset$, this is immediate.
Otherwise, $A=\emptyset$ implies
$C=B=V\setminus D_1\neq\emptyset$.
Since $C\subseteq N[X]$, we must have
$X\neq\emptyset$. Now let $v\in V\setminus(D_1\cup D_2)$.
Then $v\in B\setminus X$, and hence
$N(v)\cap D_1\neq\emptyset$. If $v\notin C$, then $N(v)\cap A\neq\emptyset$,
which implies $N(v)\cap D_2\neq\emptyset$.
Otherwise, $v\in C\subseteq N[X]$. Since $v\notin X$,
we have $N(v)\cap X\neq\emptyset$, and again
$N(v)\cap D_2\neq\emptyset$. Thus, every vertex outside $D_1\cup D_2$ has a
neighbor in each of $D_1$ and $D_2$.
Therefore, $D_1\cup D_2$ is a dual-server dominating
set of $G$.
\end{proof}

By \Cref{lem:fixed-part}, once $D_1$ is fixed,
the problem of finding a smallest possible second
server set reduces to finding a minimum cardinality
subset $X\subseteq B(D_1)$ such that
$C(D_1)\subseteq N[X]$. Recall that an instance of \textsc{Minimum Set Cover}
consists of a universe $\mathcal{U}$ and a family
$\mathcal{F}$ of subsets of $\mathcal{U}$ such that
$\bigcup_{F\in\mathcal{F}}F=\mathcal{U}$.
The objective is to find a minimum cardinality
subfamily $\mathcal{F}'\subseteq\mathcal{F}$ satisfying
$\bigcup_{F\in\mathcal{F}'}F=\mathcal{U}$.

For every nonempty proper subset $D_1$ of $V$,
we construct an instance
$\mathcal{I}(D_1)=(\mathcal{U}_{D_1},\mathcal{F}_{D_1})$
of \textsc{Minimum Set Cover} by setting $\mathcal{U}_{D_1}=C(D_1)$
and $\mathcal{F}_{D_1}
=\{T_v:v\in B(D_1)\}$,
where $T_v=N[v]\cap C(D_1)$. If several vertices define the same set $T_v$,
we retain one copy of that set together with a
representative vertex. Note that the resulting
instance is feasible, since every vertex
$v\in C(D_1)$ belongs to $T_v$. Let $\operatorname{sc}(D_1)$ denote the cardinality
of a minimum set cover of $\mathcal{I}(D_1)$.
If $C(D_1)=\emptyset$, we set
$\operatorname{sc}(D_1)=0$.

\begin{proposition}\label{prop:fixed-part-optimum}
For every nonempty proper subset $D_1$ of $V$,
the minimum cardinality of a dual-server dominating
set having $D_1$ as one part of its associated
partition is $\gamma_{D_1}
=|D_1|+|A(D_1)|+\operatorname{sc}(D_1)$.
\end{proposition}

\begin{proof}
By \Cref{lem:fixed-part}, the admissible second
server sets are precisely those of the form
$D_2=A(D_1)\cup X$, where $X\subseteq B(D_1)$
and $C(D_1)\subseteq N[X]$.
Since $D_1$, $A(D_1)$, and $X$ are pairwise disjoint,
we have $|D_1\cup D_2|=|D_1|+|A(D_1)|+|X|$. For every $X\subseteq B(D_1)$, observe that $\bigcup_{v\in X}T_v=N[X]\cap C(D_1)$.
Consequently, $C(D_1)\subseteq N[X]$ if and only if
$\{T_v:v\in X\}$ is a set cover of
$\mathcal{U}_{D_1}$. Every feasible choice of $X$ therefore gives a set
cover of cardinality at most $|X|$. Conversely,
from any set cover of cardinality $q$, we obtain
a feasible set $X$ of cardinality $q$ by selecting
one representative vertex for each set in the cover.
It follows that $\min_{\substack{X\subseteq B(D_1)\\
C(D_1)\subseteq N[X]}}|X|
=\operatorname{sc}(D_1)$.
Substituting this equality into the expression
for $|D_1\cup D_2|$ gives the desired result.
\end{proof}

Since every dual-server dominating set admits a
partition into two nonempty sets, minimizing over
all possible choices of $D_1$ yields the following
characterization.

\begin{corollary}\label{cor:exact-characterization}
For every graph $G=(V,E)$ of order at least two, $\gamma_{\mathrm{ds}}(G)
=
\min_{\emptyset\neq D_1\subsetneq V}
\{
|D_1|+|A(D_1)|+\operatorname{sc}(D_1)\}$.
\end{corollary}
\subsubsection{Algorithm and Correctness}
\label{subsec:algorithm-correctness}

Based on \Cref{cor:exact-characterization}, we
develop an exact algorithm for DSD. The algorithm
enumerates every nonempty proper subset $D_1$ of $V$
and computes a smallest possible second server set
by solving the corresponding instance of
\textsc{Minimum Set Cover}. Among all the resulting
dual-server dominating sets, the algorithm returns
one of minimum cardinality.

\begin{algorithm}[ht]
\caption{\textsc{Exact-DSD}}
\label{alg:exact-dsd}

\textbf{Input:} A graph $G=(V,E)$ with $|V|\geq 2$;\\
\textbf{Output:} A partition $(D_1^*,D_2^*)$ of a
minimum dual-server dominating set and
$\gamma_{\mathrm{ds}}(G)$;\\
\textbf{Initialization:}
$\gamma^*=\infty$,
$D_1^*=\emptyset$, and $D_2^*=\emptyset$;

\Begin{
    \For{each $\emptyset\neq D_1\subsetneq V$}{
        Compute $A=V\setminus N[D_1]$;\\
        Compute $B=N(D_1)\setminus D_1$;\\
        Compute $C=\{v\in B:N(v)\cap A=\emptyset\}$;\\

        Construct $\mathcal{U}=C$ and
        $\mathcal{F}=\{T_v=N[v]\cap C:v\in B\}$,
        retaining a representative vertex $v_T$
        for each distinct set $T\in\mathcal{F}$;\\

        Compute a minimum set cover
        $\mathcal{F}'\subseteq\mathcal{F}$ of
        $\mathcal{U}$ using an exact
        \textsc{Minimum Set Cover} algorithm;\\

        Let $X=\{v_T:T\in\mathcal{F}'\}$;\\
        Let $D_2=A\cup X$;\\

        \If{$|D_1|+|D_2|<\gamma^*$}{
            $\gamma^*=|D_1|+|D_2|$;\\
            $D_1^*=D_1$;\\
            $D_2^*=D_2$;
        }
    }
    \Return{$(D_1^*,D_2^*)$ and $\gamma^*$};
}
\end{algorithm}

We next establish the correctness of
\Cref{alg:exact-dsd}.

\begin{theorem}\label{thm:algorithm-correctness}
For every graph $G=(V,E)$ of order at least two,
\Cref{alg:exact-dsd} returns a partition
$(D_1^*,D_2^*)$ of a minimum dual-server dominating
set of $G$. In particular, $|D_1^*|+|D_2^*|=\gamma^*=\gamma_{\mathrm{ds}}(G)$.
\end{theorem}

\begin{proof}
Consider an arbitrary iteration corresponding to
a nonempty proper subset $D_1$ of $V$.
The set cover subroutine returns a minimum set
cover $\mathcal{F}'$ of $\mathcal{I}(D_1)$.
By construction, the corresponding set of
representative vertices $X$ satisfies $|X|=\operatorname{sc}(D_1)~\text{and}~C(D_1)\subseteq N[X]$.
By \Cref{lem:fixed-part}, the set
$D_1\cup D_2$, where $D_2=A(D_1)\cup X$, is a
dual-server dominating set. Moreover, $|D_1|+|D_2|
=|D_1|+|A(D_1)|+\operatorname{sc}(D_1)
=\gamma_{D_1}$. Thus, every candidate constructed by the algorithm
is feasible. Since the algorithm examines every
nonempty proper subset of $V$ and retains a candidate
of minimum cardinality, it follows from
\Cref{cor:exact-characterization} that $\gamma^*=\min_{\emptyset\neq D_1\subsetneq V}\gamma_{D_1}=\min_{\emptyset\neq D_1\subsetneq V}
\left\{
|D_1|+|A(D_1)|+\operatorname{sc}(D_1)
\right\}=\gamma_{\mathrm{ds}}(G)$.
Therefore, the returned pair $(D_1^*,D_2^*)$ is
a partition of a minimum dual-server dominating
set of $G$.
\end{proof}
\subsubsection{Running-Time Analysis}
\label{subsec:running-time}

\begin{lemma}\label{lem:set-cover-size}
For every nonempty proper subset $D_1$ of $V$,
the corresponding set cover instance
$\mathcal{I}(D_1)
=(\mathcal{U}_{D_1},\mathcal{F}_{D_1})$ satisfies $|\mathcal{U}_{D_1}|\leq n-|D_1|
\quad\text{and}\quad
|\mathcal{F}_{D_1}|\leq n-|D_1|$.
Furthermore, the instance and its representative
vertex mapping can be constructed in $O(n^2)$ time
using the adjacency matrix of $G$.
\end{lemma}

\begin{proof}
By construction, $C(D_1)\subseteq B(D_1)\subseteq V\setminus D_1$.
Consequently, $|\mathcal{U}_{D_1}|=|C(D_1)|
\leq n-|D_1|$.
Since at most one set $T_v$ is introduced for each
vertex $v\in B(D_1)$, we also have $|\mathcal{F}_{D_1}|\leq |B(D_1)|
\leq n-|D_1|$. Using the adjacency matrix, the sets $A(D_1)$,
$B(D_1)$, and $C(D_1)$ can be computed in $O(n^2)$
time. Similarly, constructing the sets
$T_v=N[v]\cap C(D_1)$ for every $v\in B(D_1)$
requires $O(n^2)$ time in total. To remove duplicate sets, we represent each set
$T_v$ by a binary incidence vector of length at
most $n$ and insert these vectors into a binary
trie, retaining one representative vertex for
each distinct vector. Since there are at most
$n$ such vectors, this step also requires
$O(n^2)$ time.
Hence, the entire construction takes $O(n^2)$ time.
\end{proof}

\begin{theorem}\label{thm:general-running-time}
Suppose that \textsc{Minimum Set Cover} on a universe
$\mathcal{U}$ and a family $\mathcal{F}$ can be solved
in $O^*(a^{|\mathcal{U}|+|\mathcal{F}|})$ time,
for some constant $a>1$.
Then \Cref{alg:exact-dsd} runs in $O^*((1+a^2)^n)$
time. Moreover, if the set cover subroutine uses
polynomial space, then \Cref{alg:exact-dsd} also
uses polynomial space.
\end{theorem}

\begin{proof}
Consider an iteration of \Cref{alg:exact-dsd}
corresponding to a subset $D_1$ of cardinality $r$.
By \Cref{lem:set-cover-size}, we have $|\mathcal{U}_{D_1}|+|\mathcal{F}_{D_1}|
\leq 2(n-r)$.
Therefore, solving the corresponding set cover
instance requires $O^*(a^{2(n-r)})$ time.
All the remaining operations in the iteration
take polynomial time. Since there are $\binom{n}{r}$ subsets of $V$
of cardinality $r$, the total running time is
\begin{align*}
T(n)
&=O^*\left(
\sum_{r=1}^{n-1}\binom{n}{r}a^{2(n-r)}
\right)\\
&=O^*\left(
\sum_{r=0}^{n}\binom{n}{r}(a^2)^{n-r}
\right)\\
&=O^*((1+a^2)^n),
\end{align*}
where the last equality follows from the binomial
theorem.

For the space complexity, the algorithm stores
the adjacency matrix, the current set cover
instance, the representative vertex mapping,
and a constant number of vertex subsets.
These structures require $O(n^2)$ space.
Furthermore, the working space of the set cover
subroutine can be reused in successive iterations.
Consequently, if the subroutine uses polynomial
space, then the entire algorithm uses polynomial
space.
\end{proof}

Van Rooij and Bodlaender
\cite{van2008design} established exact algorithms
for \textsc{Minimum Set Cover} with the following
running-time and space bounds.

\begin{theorem}[{\cite{van2008design}}]
\label{thm:set-cover-algorithm}
Let $(\mathcal{U},\mathcal{F})$ be an instance of
\textsc{Minimum Set Cover}, and put
$d=|\mathcal{U}|+|\mathcal{F}|$.
Then \textsc{Minimum Set Cover} can be solved in
\begin{enumerate}
    \item[\textup{(i)}] $O(1.2302^d)$ time and
    polynomial space;

    \item[\textup{(ii)}] $O(1.2273^d)$ time and
    exponential space.
\end{enumerate}
\end{theorem}

Combining \Cref{thm:general-running-time} with
\Cref{thm:set-cover-algorithm}, we obtain the
following result.

\begin{theorem}\label{thm:exact-dsd-complexity}
The minimum dual-server domination problem on
a graph of order $n$ can be solved in
\begin{enumerate}
    \item[\textup{(i)}] $O(2.5134^n)$ time and
    polynomial space;

    \item[\textup{(ii)}] $O(2.5063^n)$ time and
    exponential space.
\end{enumerate}
\end{theorem}

\begin{proof}
For the polynomial-space algorithm, applying
\Cref{thm:general-running-time} with $a=1.2302$
gives a running time of $O^*((1+1.2302^2)^n)
=O^*(2.51339204^n)$.
Since $2.51339204<2.5134$, the polynomial factor
can be absorbed into the slightly larger
exponential base. Consequently, the running
time is $O(2.5134^n)$.
Moreover, the set cover subroutine uses polynomial
space, and hence so does the resulting algorithm.

Similarly, applying the exponential-space
set cover algorithm with $a=1.2273$ yields $O^*((1+1.2273^2)^n)
=O^*(2.50626529^n)
=O(2.5063^n)$.
The working space of the subroutine is exponential
and can be reused between successive iterations.
Thus, the resulting algorithm uses exponential space.
\end{proof}
\section{Complexity on Restricted Graph Classes}
In this section, we study the complexity of \textsc{DSD} on restricted
graph classes. We first prove that \textsc{DSD} is NP-complete on
bipartite graphs that admit both a star representation and a comb
representation on the same partite set. We then consider planar
subcubic graphs. Banerjee et al.~\cite[Theorem~1]{banerjee2026complexity}
proved that \textsc{DSD} is NP-complete on planar graphs. We strengthen
their result by showing that \textsc{DSD} remains NP-complete on
connected planar bipartite graphs of maximum degree three. For graphs
of maximum degree at most two, we give a linear-time algorithm.

\subsection{Simultaneous Star-Convexity and Comb-Convexity}
\label{subsec:star-comb-convex}

Let $G=(X,Y,E)$ be a bipartite graph without isolated
vertices. The graph $G$ is said to be \emph{tree-convex
on $X$} if there exists an auxiliary tree $T=(X,F)$
such that, for every vertex $y\in Y$, the induced
subgraph $T[N_G(y)]$ is connected. Such a tree $T$
is called a \emph{tree representation} of $G$.

In particular, $G$ is said to be \emph{star-convex
on $X$} if $T$ can be chosen to be a star, and
\emph{comb-convex on $X$} if $T$ can be chosen to
be a comb. A \emph{comb} is a tree obtained from a path
$P=b_1b_2\cdots b_p$, called the \emph{backbone},
by attaching exactly one new pendant vertex $t_i$,
called a \emph{tooth}, to each vertex $b_i$ of $P$.
More precisely, $V(T)=\{b_1,\ldots,b_p\}
\cup\{t_1,\ldots,t_p\}$ and $E(T)=
\{b_ib_{i+1}:1\leq i<p\}
\cup
\{b_it_i:1\leq i\leq p\}$.

A bipartite graph is called \emph{tree-convex},
\emph{star-convex}, or \emph{comb-convex} if it
admits the corresponding representation on at
least one of its bipartition classes.

In this subsection, we establish that \textsc{DSD}
remains NP-complete even on bipartite graphs that
admit both a star representation and a comb
representation on the same bipartition class.


\begin{theorem}\label{thm:star-comb-convex}
For every fixed integer $q \ge 2$, DSD is NP-complete on bipartite graphs $G$ that are simultaneously star-convex and comb-convex on the same partite set, have diameter three, and satisfy $\kappa(G) = \delta(G) = q$. The result holds even when both a star representation
and a comb representation on the same partite set
are supplied as part of the input.
\end{theorem}

\begin{proof}


Given an instance $(G,K)$, a certificate consists
of two disjoint nonempty vertex sets $D_1,D_2$
and, if necessary, a star and a comb on the same
partite set of $G$. In polynomial time, we can
verify that $|D_1|+|D_2|\leq K$, that every vertex
outside $D_1\cup D_2$ has a neighbor in each of
$D_1$ and $D_2$, and that the two trees constitute
valid star and comb representations of $G$,
respectively. Moreover, the diameter and minimum degree are polynomial-time computable, and for fixed $q$, the connectivity condition $\kappa(G) = q$ can be verified in polynomial time by testing the removal of all vertex subsets of cardinality at most $q$. Thus, the problem belongs to NP.

To establish NP-hardness, we give a polynomial-time reduction from the decision version of \textsc{Set Cover}. Let $(U, \mathcal{S}, k)$ be an instance of \textsc{Set Cover}, where $U = \{u_1, \dots, u_n\}$ ($n \ge 1$), $\mathcal{S} = \{S_1, \dots, S_m\}$ is a family of subsets of $U$, and $k \in [m]$. Without loss of generality, we assume that every element of $U$ belongs to at least one set in $\mathcal{S}$. Let $\mathrm{opt}(U, \mathcal{S})$ denote the minimum cardinality of a set cover of $(U, \mathcal{S})$.

\medskip
\noindent\textbf{Construction.}
Let $(U, \mathcal{S}, k)$ be an instance of \textsc{Set Cover}, where $U = \{u_1, \dots, u_n\}$ ($n \ge 1$) is a finite universe, $\mathcal{S} = \{S_1, \dots, S_m\}$ is a family of subsets of $U$ such that every element of $U$ belongs to at least one set in $\mathcal{S}$, and $k \in [m]$. For a fixed integer $q \ge 2$, we construct a bipartite graph $G = (X, Y, E)$ as follows:
\begin{itemize}
    \item For each element $u_i \in U$ ($i \in [n]$), we introduce a vertex $x_i$ and set $P = \{x_1, \dots, x_n\}$.
    \item For each subset $S_j \in \mathcal{S}$ ($j \in [m]$), we introduce a group $F_j = \{s_{j,h} : h \in [q-1]\}$ of $q - 1$ vertices, and set $F = \bigcup_{j=1}^{m} F_j$.
    \item We introduce four pairwise disjoint auxiliary vertex sets: a backbone set $B = \{b_1, \dots, b_{n+q}\}$, an anchor set $A = \{d_1, \dots, d_q\}$, a set $Z = \{z_1, \dots, z_q\}$, and a forcing set $W = \{w_1, w_2\}$.
\end{itemize}
The partite sets of $G$ are defined as $X = B \cup P \cup A$ and $Y = Z \cup W \cup F$. The edge set $E$ is specified by the neighborhoods of the vertices in $Y$:
\begin{itemize}
    \item $N_G(z_1) = X$, and $N_G(z_h) = B \cup A$ for every $h \in \{2, \dots, q\}$;
    \item $N_G(w_1) = N_G(w_2) = B$;
    \item $N_G(s_{j,h}) = B \cup \{x_i : u_i \in S_j\}$ for every $j \in [m]$ and $h \in [q-1]$.
\end{itemize}
Clearly, $G$ is bipartite with $|X| = 2(n + q)$ and $|Y| = q + 2 + m(q - 1)$, so $G$ can be constructed in polynomial time. In Figure~\ref{fig:star-comb-set-cover}, the minimum cover
$\{S_1,S_2\}$ gives the server partition
$D_1=\{b_1,z_1\}$ and $D_2=\{b_2,z_2,s_{1,1},s_{2,1}\}$.

\begin{figure}[htbp]
\centering
\small

\textbf{(a)} Bipartite adjacency matrix of $G$\par
\medskip

\begin{tikzpicture}[x=0.66cm,y=0.46cm,font=\small]
    \foreach \lab [count=\i] in
        {b_1,b_2,b_3,b_4,b_5,x_1,x_2,x_3,d_1,d_2}
        \node[above] at (\i,6.55) {$\lab$};

    \foreach \lab/\r in {z_1/6,z_2/5,w_1/4,w_2/3}
        \node[left] at (0.45,\r) {$\lab$};
    \node[left] at (0.45,2) {$s_{1,1}$};
    \node[left] at (0.45,1) {$s_{2,1}$};

    \draw[gray!55] (0.5,0.5) rectangle (10.5,6.5);
    \foreach \r in {1.5,2.5,3.5,4.5,5.5}
        \draw[gray!25] (0.5,\r) -- (10.5,\r);
    \foreach \c in {1.5,2.5,3.5,4.5,6.5,7.5,9.5}
        \draw[gray!25] (\c,0.5) -- (\c,6.5);
    \foreach \c in {5.5,8.5}
        \draw[gray!70] (\c,0.5) -- (\c,6.5);

    \foreach \r in {1,...,6}{
        \foreach \c in {1,...,5}{
            \fill (\c,\r) circle (1.6pt);
        }
    }

    \foreach \c in {6,...,10}
        \fill (\c,6) circle (1.6pt);
    \foreach \c in {9,10}
        \fill (\c,5) circle (1.6pt);

    \foreach \c in {6,7}
        \fill (\c,2) circle (1.6pt);
    \foreach \c in {7,8}
        \fill (\c,1) circle (1.6pt);

    \node[below] at (3,0.45) {$B$};
    \node[below] at (7,0.45) {$P$};
    \node[below] at (9.5,0.45) {$A$};
\end{tikzpicture}

\par\bigskip
\textbf{(b)} Comb representation $T_1$ on $X$\par
\medskip

\begin{tikzpicture}[x=1.15cm,y=0.85cm,font=\small]
    \draw (1,0) -- (5,0);
    \foreach \i in {1,...,5}
        \draw (\i,0) -- (\i,1);

    \foreach \i/\lab in {1/x_1,2/x_2,3/x_3,4/d_1,5/d_2}{
        \fill (\i,0) circle (2pt);
        \node[below=2pt] at (\i,0) {$b_{\i}$};
        \fill (\i,1) circle (2pt);
        \node[above=2pt] at (\i,1) {$\lab$};
    }
\end{tikzpicture}

\par\bigskip
\textbf{(c)} Star representation $T_2$ on $X$\par
\medskip

\begin{tikzpicture}[x=0.80cm,y=0.90cm,font=\small]
    \coordinate (center) at (4,1.35);
    \foreach \i in {0,...,8}
        \draw (center) -- (\i,0);

    \fill (center) circle (2pt);
    \node[above=2pt] at (center) {$b_1$};

    \foreach \lab [count=\i from 0] in
        {b_2,b_3,b_4,b_5,x_1,x_2,x_3,d_1,d_2}{
        \fill (\i,0) circle (2pt);
        \node[below=2pt] at (\i,0) {$\lab$};
    }
\end{tikzpicture}

\caption{The construction for $q=2$, $S_1=\{u_1,u_2\}$, and
$S_2=\{u_2,u_3\}$. In~(a), a dot denotes adjacency between the
corresponding row and column vertices. The comb in~(b) and the
star in~(c) represent $G$ on the same partite set $X$.}
\label{fig:star-comb-set-cover}
\end{figure}

Define a comb $T_1$ on $X$ with backbone path $b_1 b_2 \cdots b_{n+q}$, where each $b_i$ ($i \in [n]$) has tooth $x_i$ and each $b_{n+h}$ ($h \in [q]$) has tooth $d_h$. Because the neighborhood of every vertex $y \in Y$ contains the entire backbone $B$, the induced subgraph $T_1[N_G(y)]$ is connected; hence $G$ is comb-convex on $X$. Similarly, let $T_2$ be the star on $X$ centered at $b_1$. Since $b_1 \in N_G(y)$ for every $y \in Y$, the induced subgraph $T_2[N_G(y)]$ is a star centered at $b_1$ and is therefore connected; hence $G$ is also star-convex on $X$.

Any two vertices in $X$ share the common neighbor $z_1$, and any two vertices in $Y$ share the common neighbor $b_1$, so every pair of vertices in the same partite set is at distance two. For any nonadjacent pair $x \in X$ and $y \in Y$, the path $x z_1 b_1 y$ has length three, and bipartiteness rules out a path of length two. Since $d_1 \in X$ and $w_1 \in Y$ are nonadjacent, it follows that $\operatorname{diam}(G) = 3$.

Next, observe that each $d_h \in A$ has neighborhood $Z$, so $\deg_G(d_h) = q$. Every $x_i \in P$ is adjacent to $z_1$ and to all $q - 1$ vertices of $F_j$ for at least one set $S_j$ containing $u_i$, giving $\deg_G(x_i) \ge q$. Every vertex in $B$ is adjacent to all vertices in $Y$, and every vertex in $Y$ is adjacent to all $n + q > q$ vertices in $B$. Hence $\delta(G) = q$. To determine the vertex connectivity, consider any set $R \subseteq V(G)$ with $|R| < q$. Since $|B| = n + q > q$, at least one vertex $b \in B \setminus R$ survives, and $b$ is adjacent to every surviving vertex in $Y \setminus R$. Moreover, every surviving vertex in $X \setminus R$ has degree at least $q$ in $G$ and therefore retains at least one neighbor in $Y \setminus R$. Consequently, $G - R$ is connected, which implies $\kappa(G) \ge q$. On the other hand, deleting $Z$ isolates $d_1$, so $\kappa(G) \le |Z| = q$. Thus $\kappa(G) = \delta(G) = q$.

\begin{claim}
$\gamma_2(G) = \gamma_{ds}(G) = \mathrm{opt}(U, \mathcal{S}) + 4$.
\end{claim}
\begin{proof}
For the upper bound, let $J \subseteq [m]$ index a minimum set cover of $(U, \mathcal{S})$, so that $|J| = \mathrm{opt}(U, \mathcal{S})$. Define $D_1 = \{b_1, z_1\}  \text{ and } D_2 = \{b_2, z_2\} \cup \{s_{j,1} : j \in J\}$.
Clearly, $D_1$ and $D_2$ are disjoint and nonempty, and $|D_1 \cup D_2| = \mathrm{opt}(U, \mathcal{S}) + 4$. Every vertex in $Y \setminus (D_1 \cup D_2)$ is adjacent to both $b_1 \in D_1$ and $b_2 \in D_2$. Every vertex in $(B \cup A) \setminus (D_1 \cup D_2)$ is adjacent to both $z_1 \in D_1$ and $z_2 \in D_2$. Finally, for each $x_i \in P$, there exists $j \in J$ with $u_i \in S_j$, so $x_i$ is adjacent to both $z_1 \in D_1$ and $s_{j,1} \in D_2$. Therefore, $D_1 \cup D_2$ is a dual-server dominating set of $G$, giving $\gamma_{ds}(G) \le \mathrm{opt}(U, \mathcal{S}) + 4$.

For the lower bound, let $D$ be an arbitrary $2$-dominating set of $G$. If $A \nsubseteq D$, then any vertex $d_h \in A \setminus D$ must have at least two neighbors in $D \cap N_G(d_h) = D \cap Z$, so $|D \cap Z| \ge 2$. Otherwise, $A \subseteq D$, which implies $|D \cap A| = q \ge 2$. In either case, $|D \cap (A \cup Z)| \ge 2$. By the same argument applied to $W$ and $B$ (since $N_G(w_1) = N_G(w_2) = B$ and $|W| = 2$), we obtain $|D \cap (W \cup B)| \ge 2$. Since $A \cup Z$, $W \cup B$, and $P \cup F$ are pairwise disjoint, it follows that $|D \cap (P \cup F)| \le |D| - 4$.
For every vertex $x_i \in P \setminus D$, we have $N_G(x_i) = \{z_1\} \cup \bigcup_{j : u_i \in S_j} F_j$. Since $|N_G(x_i) \cap D| \ge 2$, the vertex $x_i$ must have at least one neighbor in $D \cap F_j$ for some $j \in [m]$ with $u_i \in S_j$. Now define a subfamily $\mathcal{S}' \subseteq \mathcal{S}$ by taking all sets $S_j$ such that $D \cap F_j \neq \emptyset$, together with one arbitrary set $S_{j(i)} \in \mathcal{S}$ containing $u_i$ for each $x_i \in D \cap P$. Then $\mathcal{S}'$ is a set cover of $(U, \mathcal{S})$ of cardinality $|\mathcal{S}'| \le |D \cap F| + |D \cap P| = |D \cap (P \cup F)| \le |D| - 4$.
Hence $\mathrm{opt}(U, \mathcal{S}) + 4 \le |D|$. Since $D$ was an arbitrary $2$-dominating set, we obtain $\mathrm{opt}(U, \mathcal{S}) + 4 \le \gamma_2(G) \le \gamma_{ds}(G) \le \mathrm{opt}(U, \mathcal{S}) + 4$, and therefore $\gamma_2(G) = \gamma_{ds}(G) = \mathrm{opt}(U, \mathcal{S}) + 4$.
\end{proof}
Setting $K = k + 4$, it follows that $(U, \mathcal{S}, k)$ is a YES-instance of \textsc{Set Cover} if and only if $(G, K)$ is a YES-instance of DSD. This completes the proof.
\end{proof}

\subsection{NP-Completeness on Planar Subcubic Graphs}
\label{subsec:degree-dichotomy}

In this section, we investigate the computational complexity of DSD with respect to the maximum degree of the input graph. We establish a sharp complexity dichotomy: while the problem is solvable in linear time on graphs of maximum degree at most two, it becomes NP-complete when the maximum degree is three, even under the additional restrictions of connectivity, planarity, and bipartiteness.

\begin{theorem}\label{thm:degree-dichotomy}
Let $G$ be a graph of order $n\geq 2$ and size $m$.
The following statements hold:

\begin{enumerate}
    \item[\textup{(i)}] If $\Delta(G)\leq 2$, then a minimum
    dual-server dominating set of $G$, together with an
    associated partition, can be computed in
    $O(n+m)=O(n)$ time.

    \item[\textup{(ii)}] DSD is NP-complete even on connected
    planar bipartite graphs of maximum degree exactly three.
\end{enumerate}
\end{theorem}

\begin{proof}
\noindent\textbf{\textup{(i)}.}
Suppose that $\Delta(G)\leq 2$.
Let $I$ denote the set of isolated vertices of $G$,
and let $H_1,H_2,\ldots,H_t$ be its nontrivial connected
components. Since $\Delta(G)\leq 2$, every component
$H_j$ is either a path or a cycle.

Recall from \cite{chellali2026dual} that, for $r\geq 2$, $\gamma_{\mathrm{ds}}(P_r)
=\left\lceil\frac{r+1}{2}\right\rceil$,
and, for $r\geq 3$,
\[
\gamma_{\mathrm{ds}}(C_r)=
\begin{cases}
    \dfrac{r+2}{2}, & \text{if }r\equiv 2\pmod{4},\\[6pt]
    \left\lceil\dfrac{r}{2}\right\rceil,
    & \text{otherwise}.
\end{cases}
\]

For each component $H_j$, label its vertices
$v_1,v_2,\ldots,v_r$ in path or cyclic order.
We construct a set $S_j$ as follows:

\begin{itemize}
    \item If $H_j=P_r$, select all odd-indexed vertices
    and additionally select $v_r$ when $r$ is even.

    \item If $H_j=C_r$, select all odd-indexed vertices
    and additionally select $v_r$ when
    $r\equiv 2\pmod{4}$.
\end{itemize}

Assign the vertices of $S_j$, in increasing index order,
alternately to two sets $D_1^j$ and $D_2^j$.
It is straightforward to verify that every vertex of
$V(H_j)\setminus S_j$ has a neighbor in each of
$D_1^j$ and $D_2^j$. Moreover, the cardinality of $S_j$
agrees with the corresponding formula above.
Consequently, $S_j=D_1^j\cup D_2^j$ is a minimum
dual-server dominating set of $H_j$.
Every dual-server dominating set of $G$ contains $I$.
Moreover, its restriction to each nontrivial connected
component is a dual-server dominating set of that
component, possibly after repartitioning when all
vertices of the component are selected. Therefore, $\gamma_{\mathrm{ds}}(G)
\geq |I|+\sum_{j=1}^{t}\gamma_{\mathrm{ds}}(H_j)$.

If $t\geq 1$, define $D_1=I\cup\bigcup_{j=1}^{t}D_1^j
\quad\text{and}\quad
D_2=\bigcup_{j=1}^{t}D_2^j$.
Since there are no edges between distinct connected
components, $D_1\cup D_2$ is a dual-server dominating
set of $G$ attaining the above lower bound.

If $t=0$, then $G$ is edgeless, and any partition of
$V(G)$ into two nonempty sets gives an optimal solution.
Thus, in either case, $\gamma_{\mathrm{ds}}(G)
=|I|+\sum_{j=1}^{t}\gamma_{\mathrm{ds}}(H_j)$.

Finding the connected components, ordering their vertices,
and constructing the two server sets require $O(n+m)$
time. Since $\Delta(G)\leq 2$ implies $m\leq n$,
the overall running time is $O(n)$.

\noindent\textbf{\textup{(ii)}.}
Clearly, DSD belongs to NP. To establish NP-hardness, we give a polynomial-time
reduction from \textsc{Vertex Cover}, which remains
NP-complete even on $3$-connected planar cubic
graphs \cite{uehara1996np}, and hence on connected
planar cubic graphs. We first describe the construction for an arbitrary
subcubic graph $G=(V,E)$ with $|V|=n$ and $|E|=m$.
For each vertex $v\in V$, associate its incident edges
with distinct indices in $[3]$. We denote by $e_{v,i}$
the edge associated with index $i$, whenever such
an edge exists. We construct a graph $G'$ as follows:

\begin{itemize}
    \item For each vertex $v\in V$, introduce a path
    \[
    H_v:x_{v,1},y_{v,1},x_{v,2},y_{v,2},
    x_{v,3},y_{v,3},x_{v,4}.
    \]

    \item For each edge $e\in E$, introduce two vertices
    $m_e$ and $\ell_e$ joined by an edge.

    \item For every vertex $v\in V$ and every index
    $i\in[3]$ for which $e_{v,i}$ exists, add the edge
    $y_{v,i}m_{e_{v,i}}$.
\end{itemize}

By construction, $G'$ is bipartite with partite sets
\[
\begin{aligned}
X={}&\{x_{v,i}:v\in V,\ i\in[4]\}
      \cup\{m_e:e\in E\},\\
Y={}&\{y_{v,i}:v\in V,\ i\in[3]\}
      \cup\{\ell_e:e\in E\}.
\end{aligned}
\]
Every vertex of $G'$ has degree at most three.
Moreover, if $E\neq\emptyset$, then every vertex
$m_e$ has degree exactly three, and hence
$\Delta(G')=3$. The constructed graph has $7n+2m$ vertices and
$6n+3m$ edges. Clearly, the construction takes
polynomial time.  An illustration of the proposed construction is given in Figure~\ref{fig:subcubic-construction}.

\begin{figure}[htbp]
\centering
\resizebox{0.65\linewidth}{!}{%
\begin{tikzpicture}[
    font=\small,
    vertex/.style={
        circle,
        draw=black,
        fill=black,
        inner sep=0pt,
        minimum size=4.5pt
    },
    port/.style={
        circle,
        draw=black,
        fill=white,
        inner sep=0pt,
        minimum size=5.5pt
    },
    middle/.style={
        rectangle,
        draw=black,
        fill=gray!35,
        inner sep=0pt,
        minimum size=5.5pt
    },
    gadget/.style={
        draw=gray,
        densely dashed,
        rounded corners=3pt,
        thin
    },
    line/.style={
        draw=black,
        semithick
    }
]


\node[vertex,label=right:$v$]
    (v) at (0,-2.5) {};

\node[vertex,label=above:$u_1$]
    (u1) at (0,-0.9) {};

\node[vertex,label=below:$u_2$]
    (u2) at (-1.35,-4.0) {};

\node[vertex,label=below:$u_3$]
    (u3) at (1.35,-4.0) {};

\draw[line]
    (v)--node[left] {$e_1$}(u1);

\draw[line]
    (v)--node[above left] {$e_2$}(u2);

\draw[line]
    (v)--node[above right] {$e_3$}(u3);


\draw[-{Stealth[length=3mm]},thick]
    (1.9,-2.5)--(3.3,-2.5);


\draw[gadget]
    (3.65,-0.40) rectangle (11.65,0.85);

\node at (7.65,1.12) {$H_v$};


\node[vertex,label=above:$x_{v,1}$]
    (vx1) at (4.05,0) {};

\node[port,label=above:$y_{v,1}$]
    (vy1) at (5.25,0) {};

\node[vertex,label=above:$x_{v,2}$]
    (vx2) at (6.45,0) {};

\node[port,label=above:$y_{v,2}$]
    (vy2) at (7.65,0) {};

\node[vertex,label=above:$x_{v,3}$]
    (vx3) at (8.85,0) {};

\node[port,label=above:$y_{v,3}$]
    (vy3) at (10.05,0) {};

\node[vertex,label=above:$x_{v,4}$]
    (vx4) at (11.25,0) {};


\draw[line]
    (vx1)--(vy1)--(vx2)--(vy2)
    --(vx3)--(vy3)--(vx4);


\foreach \i/\X in {1/5.25,2/7.65,3/10.05}
{


    \draw[gadget]
        ({\X-0.85},-2.15)
        rectangle
        ({\X+1.20},-7.30);


    \node at ({\X+0.15},-7.60)
        {$H_{u_{\i}}$};


    \node[vertex,label=right:$x_{u_{\i},1}$]
        (ux-\i-1) at (\X,-2.65) {};

    \node[port,label=right:$y_{u_{\i},1}$]
        (uy-\i-1) at (\X,-3.35) {};

    \node[vertex,label=right:$x_{u_{\i},2}$]
        (ux-\i-2) at (\X,-4.05) {};

    \node[port,label=right:$y_{u_{\i},2}$]
        (uy-\i-2) at (\X,-4.75) {};

    \node[vertex,label=right:$x_{u_{\i},3}$]
        (ux-\i-3) at (\X,-5.45) {};

    \node[port,label=right:$y_{u_{\i},3}$]
        (uy-\i-3) at (\X,-6.15) {};

    \node[vertex,label=right:$x_{u_{\i},4}$]
        (ux-\i-4) at (\X,-6.85) {};


    \draw[line]
        (ux-\i-1)--(uy-\i-1)
        --(ux-\i-2)--(uy-\i-2)
        --(ux-\i-3)--(uy-\i-3)
        --(ux-\i-4);
}


\foreach \i/\X in {1/5.25,2/7.65,3/10.05}
{


    \node[middle,label=left:$m_{e_{\i}}$]
        (m-\i) at (\X,-1.25) {};


    \node[vertex,label=above:$\ell_{e_{\i}}$]
        (l-\i) at ({\X+0.85},-1.25) {};


    \draw[line]
        (vy\i)--(m-\i);


    \draw[line]
        (m-\i)--(l-\i);


    \draw[line,rounded corners=2pt]
        (m-\i)
        --(\X,-1.85)
        --({\X-0.55},-1.85)
        --({\X-0.55},-3.35)
        --(uy-\i-1);
}


\node at (0,-8.30)
    {$(a)\quad G=K_{1,3}$};

\node at (7.65,-8.30)
    {$(b)\quad G'$};

\end{tikzpicture}%
}
\caption{Illustration of the reduction from
\textsc{Vertex Cover} to \textsc{DSD} for the
subcubic graph $G=K_{1,3}$.
In \textup{(a)}, $G$ is the original graph.
In \textup{(b)}, each vertex $v$ of $G$ is replaced
by a seven-vertex path gadget $H_v$, indicated by
a dashed rectangle. Each edge $e=uv$ is represented
by a vertex $m_e$ and its pendant neighbor $\ell_e$,
where $m_e$ is adjacent to the corresponding
connection vertices in $H_u$ and $H_v$.}
\label{fig:subcubic-construction}
\end{figure}
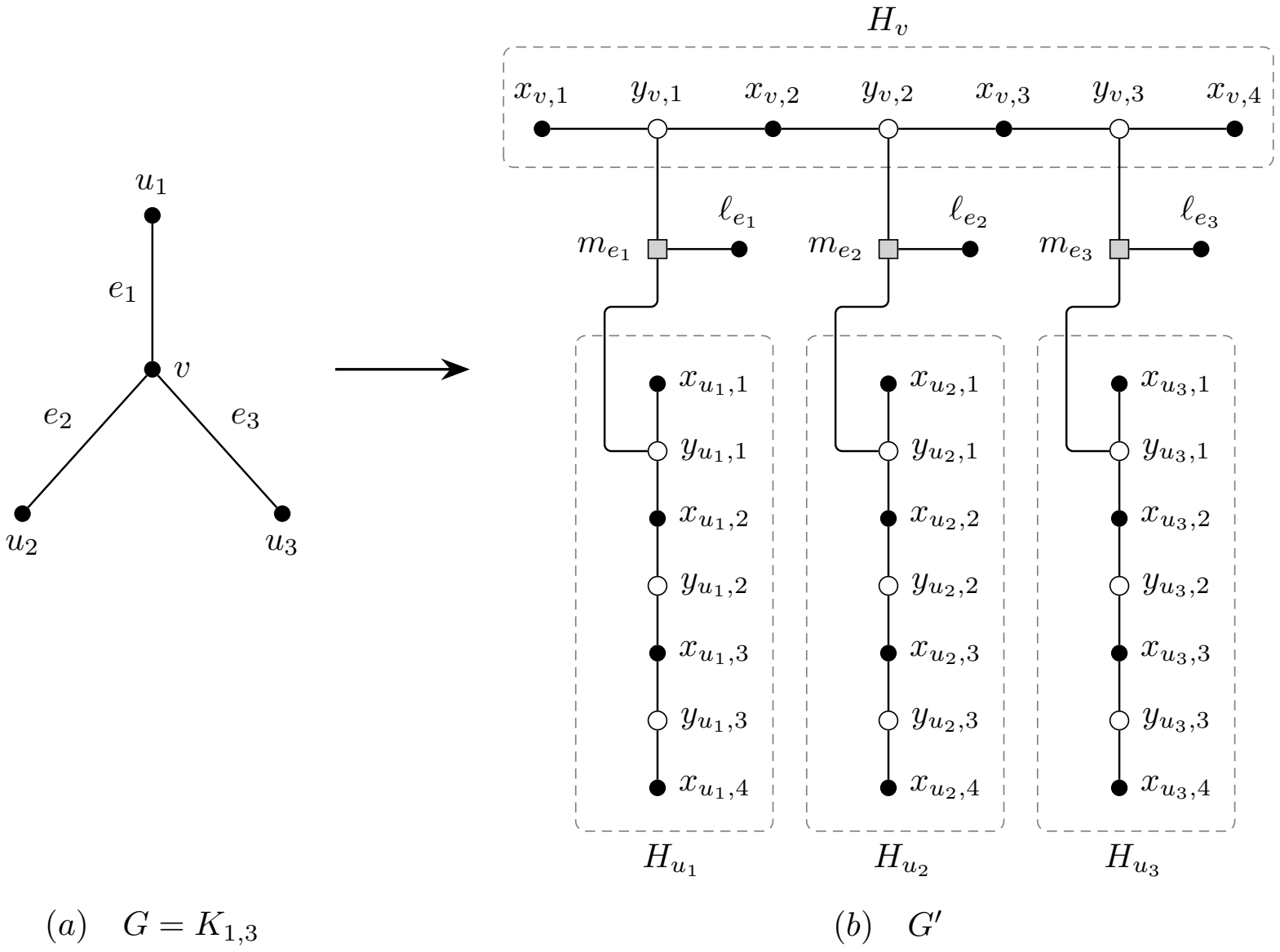

Let $\tau(G)$ denote the vertex cover number of $G$.
The following lemma establishes the correctness of
the reduction.

\begin{lemma}\label{lem:subcubic-reduction}
For every subcubic graph $G$ of order $n$ and size $m$,
the graph $G'$ constructed above satisfies $\gamma_{\mathrm{ds}}(G')=4n+m+\tau(G)$.
Moreover, from any dual-server dominating set $S$ of
$G'$, a vertex cover $C$ of $G$ satisfying $|C|\leq |S|-4n-m$
can be constructed in polynomial time.
\end{lemma}

\begin{proof}
Let $C$ be a minimum vertex cover of $G$.
We construct two disjoint sets $D_1$ and $D_2$
as follows.

For every vertex $v\in C$, put $x_{v,1},y_{v,1},y_{v,3}\in D_1
\quad\text{and}\quad
x_{v,4},y_{v,2}\in D_2$.
For every vertex $v\in V\setminus C$, put $x_{v,1},x_{v,3}\in D_1~\text{and}~x_{v,2},x_{v,4}\in D_2$. Since $C$ is a vertex cover of $G$, every edge
$e=uv\in E$ has at least one endpoint in $C$.
Consequently, at least one of the two $y$-vertices
adjacent to $m_e$ has already been selected.
Place $\ell_e$ in the part opposite to that of one
such selected vertex. Let $S=D_1\cup D_2$.
For every $v\in V$, each unselected vertex of $H_v$
has a neighbor in each of $D_1$ and $D_2$ within $H_v$.
Furthermore, by the choice of the part containing
$\ell_e$, every vertex $m_e$ has a neighbor in both
$D_1$ and $D_2$. Thus, $S$ is a dual-server dominating set of $G'$.
Moreover, $|S|=5|C|+4(n-|C|)+m=4n+m+\tau(G)$.
Consequently, $\gamma_{\mathrm{ds}}(G')\leq 4n+m+\tau(G)$.

For the reverse inequality, let $S$ be an arbitrary
dual-server dominating set of $G'$.
For every vertex $v\in V$, the vertices $x_{v,1}$
and $x_{v,4}$ are pendant vertices and hence belong
to $S$.

Since $x_{v,2}$ has degree two, either $x_{v,2}\in S$
or both of its neighbors belong to $S$.
In particular, $S\cap\{y_{v,1},x_{v,2}\}\neq\emptyset$.
Similarly, $S\cap\{x_{v,3},y_{v,3}\}\neq\emptyset$.
Since these two sets are disjoint and contain neither
$x_{v,1}$ nor $x_{v,4}$, we obtain $|S\cap V(H_v)|\geq 4$.

We claim that equality holds only if $S\cap V(H_v)
=\{x_{v,1},x_{v,2},x_{v,3},x_{v,4}\}$.
Indeed, if $|S\cap V(H_v)|=4$, the preceding
observations imply that $y_{v,2}\notin S$.
Therefore, if $x_{v,2}\notin S$, it has at most
one neighbor in $S$, a contradiction.
Thus, $x_{v,2}\in S$. By the same argument,
$x_{v,3}\in S$. This proves the claim. In particular, whenever $S$ contains a $y$-vertex
of $H_v$, we have $|S\cap V(H_v)|\geq 5$.

Define $C'=\{v\in V:
S\cap\{y_{v,1},y_{v,2},y_{v,3}\}\neq\emptyset\}$,
and let $E_0=\{uv\in E:u,v\notin C'\}$
be the set of edges not covered by $C'$. Since every $\ell_e$ is a pendant vertex, we have
$\ell_e\in S$ for every $e\in E$.
Moreover, for each $e\in E_0$, neither of the two
$y$-vertices adjacent to $m_e$ belongs to $S$.
Thus, if $m_e\notin S$, its only neighbor in $S$
would be $\ell_e$, contradicting the dual-server
domination condition. Hence, $m_e\in S$ for
every $e\in E_0$.

Combining these observations, we obtain $|S|\geq 5|C'|+4(n-|C'|)+m+|E_0|=4n+m+|C'|+|E_0|$.
Construct a vertex cover $C$ of $G$ by adding to
$C'$ one arbitrary endpoint of every edge in $E_0$.
Clearly, this construction takes polynomial time,
and $|C|\leq |C'|+|E_0|\leq |S|-4n-m$.
Since $\tau(G)\leq |C|$, we obtain $|S|\geq 4n+m+\tau(G)$.
As $S$ was arbitrary, $\gamma_{\mathrm{ds}}(G')\geq 4n+m+\tau(G)$.

Combining both inequalities gives $\gamma_{\mathrm{ds}}(G')=4n+m+\tau(G)$.
This completes the proof.
\end{proof}

We now complete the NP-hardness proof.
Let $(G,k)$ be an instance of \textsc{Vertex Cover},
where $G$ is a connected planar cubic graph.
Fix a planar embedding of $G$, and associate the three
edges incident with each vertex $v$ with the indices
$1,2,3$ according to their cyclic order in the embedding. Construct $G'$ as described above. The graph $G'$ is connected since $G$ is connected
and every vertex gadget $H_v$ is connected.
Moreover, $G'$ is planar: each vertex gadget can be
embedded in a small neighborhood of the corresponding
vertex of $G$, with the three $y$-vertices arranged
according to the cyclic order of the incident edges.
The connections between vertex gadgets can then be
drawn along the corresponding edges of the planar
embedding of $G$ without introducing crossings.
The pendant vertices $\ell_e$ can also be added
without violating planarity. As established above, $G'$ is bipartite and has
maximum degree exactly three.

Set $K=4n+m+k$. By \Cref{lem:subcubic-reduction}, $\tau(G)\leq k\text{ if and only if}
\gamma_{\mathrm{ds}}(G')\leq K$.
Therefore, $(G,k)$ is a YES-instance of
\textsc{Vertex Cover} if and only if $(G',K)$ is
a YES-instance of DSD.

Since the construction takes polynomial time and
$G'$ is a connected planar bipartite graph of maximum
degree exactly three, the desired NP-hardness follows.
Together with membership in NP, this proves statement
\textup{(ii)}.
\end{proof}


\section{APX-Completeness on Bipartite Subcubic Graphs}
\label{sec:approximation-hardness}

Having established that DSD remains NP-complete even on connected planar bipartite graphs of maximum degree three, it is natural to investigate its approximability under bounded-degree restrictions. In this section, we prove that minimum dual-server domination is APX-complete on bipartite subcubic graphs. Consequently, the problem admits no polynomial-time approximation scheme (PTAS) on this graph class unless $P = NP$.

To establish APX-hardness, we use an $L$-reduction.
Recall that an $L$-reduction from a minimization
problem $\Pi_1$ to a minimization problem $\Pi_2$
consists of two polynomial-time computable mappings
$f$ and $g$, and two positive constants $\alpha$
and $\beta$, satisfying the following conditions:

\begin{enumerate}
    \item For every instance $I$ of $\Pi_1$,
    $f(I)$ is an instance of $\Pi_2$ satisfying
    \[
    \operatorname{OPT}_{\Pi_2}(f(I))
    \leq \alpha\operatorname{OPT}_{\Pi_1}(I).
    \]

    \item For every feasible solution $S$ of $f(I)$,
    $g(I,S)$ is a feasible solution of $I$ satisfying
    \[
    \begin{aligned}
    &\left|
    \operatorname{cost}_{\Pi_1}(I,g(I,S))
    -\operatorname{OPT}_{\Pi_1}(I)
    \right|\\
    &\qquad\leq
    \beta\left|
    \operatorname{cost}_{\Pi_2}(f(I),S)
    -\operatorname{OPT}_{\Pi_2}(f(I))
    \right|.
    \end{aligned}
    \]
\end{enumerate}

An $L$-reduction from an APX-hard optimization problem
to another optimization problem establishes the
APX-hardness of the latter.

\begin{theorem}\label{thm:apx-completeness}
Minimum dual-server domination is APX-complete on
bipartite subcubic graphs. 
\end{theorem}

\begin{proof}
We first establish membership in APX.
Let $H$ be a bipartite subcubic graph of order $N$,
and let $D^*$ be a minimum dual-server dominating
set of $H$. Since every vertex outside $D^*$ has at least two
neighbors in $D^*$, and every vertex of $D^*$ has
degree at most three, counting the edges between
$D^*$ and $V(H)\setminus D^*$ gives $2(N-|D^*|)\leq 3|D^*|$ consequently, $\gamma_{\mathrm{ds}}(H)=|D^*|
\geq \frac{2N}{5}$. Since $V(H)$ itself is a dual-server dominating
set, with respect to any partition into two
nonempty sets, a feasible solution of cardinality
at most $\frac{5}{2}\cdot\gamma_{\mathrm{ds}}(H)$
can be obtained in polynomial time.
Thus, minimum dual-server domination on bipartite
subcubic graphs belongs to APX. 

We now establish APX-hardness through an L-reduction
from \textsc{Minimum Vertex Cover} restricted to
subcubic graphs without isolated vertices and
containing at least one edge.
\textsc{Minimum Vertex Cover} is known to be
APX-complete on subcubic graphs~\cite{alimonti1997hardness, alimonti2000some}.
The above restriction preserves APX-hardness,
since isolated vertices can be removed without
affecting the vertex cover number, and edgeless
instances can be solved optimally in polynomial
time. Let $G=(V,E)$ be an instance of this
restricted problem, where $|V|=n$ and $|E|=m$. Let $G'=f(G)$ be the bipartite subcubic graph
constructed in the proof of
\Cref{lem:subcubic-reduction}.
By that lemma,
\begin{equation}
\label{eq:apx-optimum}
\gamma_{\mathrm{ds}}(G')=4n+m+\tau(G).
\end{equation}
Furthermore, from any dual-server dominating set
$S$ of $G'$, a vertex cover $C=g(G,S)$ of $G$
satisfying
\begin{equation}
\label{eq:apx-solution}
|C|\leq |S|-4n-m
\end{equation}
can be constructed in polynomial time. We show that the mappings $f$ and $g$ satisfy
the two conditions of an $L$-reduction.

\noindent\textbf{Condition 1.}

Let $C^*$ be a minimum vertex cover of $G$, so that
$|C^*|=\tau(G)$. Since $G$ has no isolated vertices and
$V\setminus C^*$ is an independent set, every vertex
of $V\setminus C^*$ has at least one neighbor
in $C^*$. As $\Delta(G)\leq 3$, it follows that $n-|C^*|\leq 3|C^*|$,
and hence $n\leq 4\tau(G)$. Furthermore, every edge of $G$ has at least one
endpoint in $C^*$. Therefore, $m\leq \sum_{v\in C^*}\deg_G(v)
\leq 3\tau(G)$. Substituting these inequalities into
\eqref{eq:apx-optimum}, we obtain
\begin{align*}
\gamma_{\mathrm{ds}}(G')
&=4n+m+\tau(G)\\
&\leq 16\tau(G)+3\tau(G)+\tau(G)\\
&=20\tau(G).
\end{align*}

Thus, the first condition of an $L$-reduction
is satisfied with $\alpha=20$.

\noindent\textbf{Condition 2.}

Let $S$ be an arbitrary dual-server dominating
set of $G'$, and let $C=g(G,S)$ be the vertex cover
of $G$ obtained using the construction in
\Cref{lem:subcubic-reduction}. By \eqref{eq:apx-solution}, we have
\begin{align*}
|C|-\tau(G)
&\leq |S|-4n-m-\tau(G)\\
&=|S|-\gamma_{\mathrm{ds}}(G'),
\end{align*}
where the equality follows from
\eqref{eq:apx-optimum}. Since $C$ and $S$ are feasible solutions to their
respective minimization problems, both differences
are nonnegative. Consequently, $\bigl||C|-\tau(G)\bigr|
\leq
\bigl||S|-\gamma_{\mathrm{ds}}(G')\bigr|$. Thus, the second condition of an $L$-reduction
is satisfied with $\beta=1$. Since both mappings $f$ and $g$ are computable
in polynomial time, we obtain an $L$-reduction
with constants $\alpha=20$ and $\beta=1$ from
\textsc{Minimum Vertex Cover} on subcubic graphs
to minimum dual-server domination on bipartite
subcubic graphs. Therefore, minimum dual-server domination is
APX-hard on bipartite subcubic graphs.
Together with membership in APX, this establishes
the desired APX-completeness.
\end{proof}

\begin{corollary}\label{cor:no-ptas}
Minimum dual-server domination admits no
polynomial-time approximation scheme on bipartite
subcubic graphs, unless $\mathrm{P}=\mathrm{NP}$.
\end{corollary}

\section{Combinatorial Bounds}
\label{subsec:sharp-bounds}

In this section, we establish two upper bounds on the dual-server
domination number of a graph $G$ of order $n$. The first bound is
in terms of $n$ and $k=\gamma_2(G)$. For every fixed $k\ge 2$, we
construct infinitely many connected bipartite graphs attaining this
bound. For $k\ge 3$, the same construction shows that both
$\gamma_{\rm ds}(G)-\gamma_2(G)$ and
$\gamma_{\rm ds}(G)/\gamma_2(G)$ can be arbitrarily large even
when $\gamma_2(G)=k$ is fixed. We then use a probabilistic argument
to obtain a second upper bound in terms of $n$ and the minimum
degree $\delta(G)$.
\subsection{A Sharp Bound in Terms of the 2-Domination Number}

Although $\gamma_2(G)$ and $\gamma_{\mathrm{ds}}(G)$ coincide on
strongly chordal graphs and chordal bipartite graphs, their difference
can be arbitrarily large. Banerjee et al.~\cite{banerjee2026complexity}
constructed, for every $t\ge 2$, a split graph $H_t$ of order $3+3t$
with $\gamma_2(H_t)=3$ and $\gamma_{\mathrm{ds}}(H_t)=3+t$.
Their construction therefore gives an unbounded difference and ratio
when $\gamma_2(G)=3$. In this subsection, we establish a sharp upper
bound on $\gamma_{\mathrm{ds}}(G)$ in terms of the order of $G$ and
$k=\gamma_2(G)$. The graphs $H_t$ attain this bound for $k=3$.
We prove that, for every fixed $k\ge 2$, the bound is attained by
infinitely many connected bipartite graphs. For each fixed $k\ge 3$,
both the difference and the ratio are unbounded within this family.

\begin{theorem}\label{thm:sharp-bound}
Let $G$ be a graph of order $n$, and let $k=\gamma_2(G)$.
Define
\[
\rho_k=
\begin{cases}
    \dfrac{k-2}{2(k-1)}, & \text{if } k \text{ is even},\\[6pt]
    \dfrac{k-1}{2k}, & \text{if } k \text{ is odd}.
\end{cases}
\]
Then $k\leq\gamma_{\mathrm{ds}}(G)
\leq k+\left\lfloor\rho_k(n-k)\right\rfloor$.
In particular, if $k<n$, then $\gamma_{\mathrm{ds}}(G)
\leq\left\lfloor\frac{n+k-1}{2}\right\rfloor$,
whereas $k=n$ implies $\gamma_{\mathrm{ds}}(G)=n$.
\end{theorem}

\begin{proof}
The lower bound follows from the fact that every
dual-server dominating set is a $2$-dominating set.

Let $D$ be a minimum $2$-dominating set of $G$, with
$|D|=k$. Put $a=\lfloor k/2\rfloor$ and
$b=\lceil k/2\rceil$. Choose uniformly at random an
$a$-element subset $D_1$ of $D$, and let
$D_2=D\setminus D_1$. Since $k\geq 2$, both sets
are nonempty. Let $F$ be the set of vertices in $V(G)\setminus D$
that do not have a neighbor in each of $D_1$ and $D_2$.
For every vertex $v\in V(G)\setminus D$, fix two
distinct vertices $u,w\in N_G(v)\cap D$.
If $v\in F$, then $u$ and $w$ must belong to the same
part of the partition. Therefore, $\Pr(v\in F)
\leq
\frac{\binom{a}{2}+\binom{b}{2}}{\binom{k}{2}}
=\rho_k$.
By linearity of expectation, $\mathbb{E}[|F|]
=\sum_{v\in V(G)\setminus D}\Pr(v\in F)
\leq\rho_k(n-k)$.
Consequently, there exists a partition of $D$ for which $|F|\leq\left\lfloor\rho_k(n-k)\right\rfloor$. Fix such a partition and define
$D_1'=D_1\cup F$ and $D_2'=D_2$.
By the definition of $F$, every vertex outside
$D_1'\cup D_2'$ has a neighbor in each of $D_1'$
and $D_2'$. Thus, $D_1'\cup D_2'$ is a dual-server
dominating set, and hence $\gamma_{\mathrm{ds}}(G)
\leq k+|F|
\leq k+\left\lfloor\rho_k(n-k)\right\rfloor$.

If $k=n$, the desired equality follows immediately.
Otherwise, since $\rho_k<1/2$, we obtain
\[
\gamma_{\mathrm{ds}}(G)
\leq k+\left\lfloor\frac{n-k-1}{2}\right\rfloor
=\left\lfloor\frac{n+k-1}{2}\right\rfloor.
\]
This completes the proof.
\end{proof}

We next construct an infinite family of connected
bipartite graphs demonstrating that the bound in
\Cref{thm:sharp-bound} is sharp. The construction
also shows that the difference and the ratio between
the two domination parameters can be arbitrarily large,
even when the $2$-domination number is fixed.

\begin{theorem}\label{thm:dsd-sharpness-every-k}
For every fixed integer \(k\ge 2\), there exist infinitely many connected
bipartite graphs \(G\) such that \(\gamma_2(G)=k\) and
\(\gamma_{\rm ds}(G)=k+\lfloor \rho_k(n-k)\rfloor\), where \(n=|V(G)|\),
\(\rho_k=(k-2)/(2(k-1))\) if \(k\) is even, and
\(\rho_k=(k-1)/(2k)\) if \(k\) is odd.
\end{theorem}

\begin{proof}
Fix \(k\ge 2\) and an integer \(M\ge k\). Let
\(U=\{u_1,\ldots,u_k\}\) be an independent set. For each
\(1\le i<j\le k\), introduce a set \(I_{ij}\) of \(M\) new vertices,
each with neighborhood exactly \(\{u_i,u_j\}\). Take the sets
\(I_{ij}\) to be pairwise disjoint. The resulting graph \(G_{k,M}\)
is connected and bipartite, with parts \(U\) and
\(\bigcup_{1\le i<j\le k} I_{ij}\). Put \(P=\binom{k}{2}\) and
\(Q=\lfloor k^2/4\rfloor\). Then \(n=|V(G_{k,M})|=k+MP\).

We first show that \(\gamma_2(G_{k,M})=k\). Every vertex outside \(U\)
has exactly two neighbors in \(U\), so \(U\) is a 2-dominating set.
Conversely, let \(D\) be any 2-dominating set. If \(U\subseteq D\),
then \(|D|\ge k\). Otherwise, choose a pair \(\{u_i,u_j\}\), with
\(i<j\), having at least one endpoint outside \(D\). Every vertex of
\(I_{ij}\) has at most one neighbor in \(D\), so \(I_{ij}\subseteq D\).
Hence \(|D|\ge M\ge k\), proving the equality.

We next show that \(\gamma_{\rm ds}(G_{k,M})=k+M(P-Q)\). For the upper
bound, select all vertices of \(U\), coloring \(\lfloor k/2\rfloor\)
of them red and the remaining \(\lceil k/2\rceil\) blue. Exactly
\(\lfloor k/2\rfloor\lceil k/2\rceil=Q\) pairs have opposite colors.
For each of the remaining \(P-Q\) pairs \(\{u_i,u_j\}\), select all
vertices of \(I_{ij}\) and color them red. Every unselected vertex
then has one red neighbor and one blue neighbor. Thus
\(\gamma_{\rm ds}(G_{k,M})\le k+M(P-Q)\).

For the reverse inequality, let \(S\) be any dual-server dominating
set with server partition \((S_1,S_2)\). Put \(r=|S_1\cap U|\) and
\(b=|S_2\cap U|\). A vertex of \(I_{ij}\) can lie outside \(S\) only
if one of \(u_i,u_j\) belongs to \(S_1\) and the other belongs to
\(S_2\). Exactly \(rb\) pairs satisfy this condition. For each of
the other \(P-rb\) pairs, all \(M\) vertices of \(I_{ij}\) belong
to \(S\). Consequently, \(|S|\ge r+b+M(P-rb)\).

If \(r+b=k\), then \(rb\le\lfloor k^2/4\rfloor=Q\), and hence
\(|S|\ge k+M(P-Q)\). If \(r+b\le k-1\), then
\(rb\le\lfloor (k-1)^2/4\rfloor\le Q-1\). It follows that
\(|S|\ge M(P-Q+1)\ge k+M(P-Q)\), where the last inequality uses
\(M\ge k\). This proves \(\gamma_{\rm ds}(G_{k,M})=k+M(P-Q)\).

Finally, substituting \(k=2t\) and \(k=2t+1\), respectively, gives
\((P-Q)/P=\rho_k\) in both cases. Since \(n-k=MP\), we obtain
\(\rho_k(n-k)=M(P-Q)\), which is an integer. Therefore,
\(\gamma_{\rm ds}(G_{k,M})=k+\lfloor\rho_k(n-k)\rfloor\).
For fixed \(k\), varying \(M\ge k\) gives graphs of infinitely many
distinct orders.
\end{proof}

For every fixed integer $k\geq3$, we have $\rho_k>0$.
Consequently, both the difference
$\gamma_{\mathrm{ds}}(G_{k,M})-\gamma_2(G_{k,M})$
and the ratio
$\gamma_{\mathrm{ds}}(G_{k,M})/\gamma_2(G_{k,M})$
tend to infinity as $M\to\infty$.
This yields the following corollary.
\begin{corollary}
For every fixed integer $k\geq 3$, both the difference
$\gamma_{\mathrm{ds}}(G)-\gamma_2(G)$
and the ratio
$\gamma_{\mathrm{ds}}(G)/\gamma_2(G)$
are unbounded, even on connected bipartite graphs
with $\gamma_2(G)=k$.
\end{corollary}
\subsection{An Upper Bound in Terms of Minimum Degree}

Let $G$ be a graph of order $n$ and minimum degree $\delta$.
For $\delta\ge 1$, the classical domination bound presented by
Alon and Spencer~\cite{alon2001probabilistic} gives
$\gamma(G)\le \frac{1+\ln(\delta+1)}{\delta+1}\,n$.
We adapt the probabilistic argument to two server classes and prove
that, for $\delta\ge 2$,
$\gamma_{\mathrm{ds}}(G)\le \frac{2(1+\ln(\delta+1))}{\delta+1}\,n$.

\begin{theorem}\label{thm:min-degree-bound}
For every graph $G = (V, E)$ of order $n$ with minimum degree $\delta = \delta(G) \ge 2$,
\[
\gamma_{\rm ds}(G) \le \frac{2\bigl(1 + \ln(\delta + 1)\bigr)}{\delta + 1}\, n.
\]
\end{theorem}

\begin{proof}
Set $p = \frac{\ln(\delta + 1)}{\delta + 1}$. Since the function $x \mapsto \frac{\ln x}{x}$ is strictly decreasing on $[e, \infty)$ and $\frac{\ln e}{e} < \frac{1}{2}$, we have $0 < p < \frac{1}{2}$ for every $\delta \ge 2$. Independently for each vertex $v \in V$, place $v$ into a set $D'_1$ with probability $p$, into a set $D'_2$ with probability $p$, and leave $v$ unselected with probability $1 - 2p$. Clearly, $D'_1$ and $D'_2$ are disjoint. Let $B$ be the set of vertices in $V \setminus (D'_1 \cup D'_2)$ that have no neighbor in $D'_1$ or no neighbor in $D'_2$.

Fix $v\in V$, let $d=\deg_G(v)$, and for $i\in[2]$ let $E_i(v)$
be the event that $v$ is unselected and $N_G(v)\cap D'_i=\emptyset$.
The assignments of the $d+1$ distinct vertices in $\{v\}\cup N_G(v)$
are independent. Hence, for each $i\in[2]$, $\Pr(E_i(v))
=(1-2p)(1-p)^d
\le (1-p)^{d+1}
\le (1-p)^{\delta+1}$. By the union bound and the inequality $1-p \le e^{-p}$, we obtain $\Pr(v\in B)=\Pr(E_1(v)\cup E_2(v))\leq \Pr(E_1(v))+\Pr(E_2(v))\le 2(1-p)^{\delta+1}
\le 2e^{-p(\delta+1)}$. Further, by linearity of expectation,
\[
\mathbb{E}\bigl[|D'_1| + |D'_2| + |B|\bigr] \le 2pn + 2ne^{-p(\delta + 1)} = \frac{2\bigl(1 + \ln(\delta + 1)\bigr)}{\delta + 1}\, n.
\]
Hence there exists a realization of $(D'_1, D'_2, B)$ for which $|D'_1 \cup D'_2 \cup B| \le \frac{2(1 + \ln(\delta + 1))}{\delta + 1}\, n$.

Let $D = D'_1 \cup D'_2 \cup B$. If $D = V$, then since $n \ge \delta + 1 \ge 3$, any partition of $D$ into two nonempty sets yields a dual-server dominating set of $G$. Otherwise, $V \setminus D \neq \emptyset$; by the definition of $B$, every vertex $v \in V \setminus D$ has at least one neighbor in $D'_1$ and at least one neighbor in $D'_2$, which in particular implies that both $D'_1$ and $D'_2$ are nonempty. Setting $D_1 = D'_1 \cup B$ and $D_2 = D'_2$ therefore gives a valid partition of $D$ into two nonempty disjoint sets such that every vertex outside $D$ has a neighbor in each of $D_1$ and $D_2$. Thus $\gamma_{\rm ds}(G) \le |D| \le \frac{2(1 + \ln(\delta + 1))}{\delta + 1}\, n$.
\end{proof}

\section{Conclusion}
\label{sec:conclusion}

We studied dual-server domination and its relationship with $2$-domination. On strongly chordal and chordal bipartite graphs, every $2$-dominating set admits a server partition, so the two parameters coincide. We answered Rautenbach's question by showing that Minimum $2$-Domination is polynomial-time solvable on strongly chordal graphs, and we extended this to Minimum Dual-Server Domination. For general graphs, we gave a sharp upper bound on $\gamma_{\rm ds}$ in terms of $\gamma_2$ and $n$, a minimum-degree-based bound, and an NP-hardness proof for deciding whether $\gamma_{\rm ds}=\gamma_2$. Our constructions show that both the difference and the ratio between the two parameters can be arbitrarily large, even on connected bipartite graphs with fixed $\gamma_2\ge 3$.

Algorithmically, we gave an $O(2.5063^n)$ exact algorithm via a reduction to \textsc{Minimum Set Cover}, proved NP-completeness on bipartite graphs that are both star-convex and comb-convex, obtained a dichotomy with respect to the maximum degree, and showed APX-completeness on bipartite subcubic graphs. Future work includes characterizing the graph classes in which every $2$-dominating set admits a server partition and developing faster exact algorithms.

\bibliographystyle{plainurl}

\bibliography{Bibfile}

\end{document}